\documentclass{aa}

\usepackage{graphicx}
\usepackage{amsmath}
\usepackage{amssymb}
\usepackage{xspace}
\usepackage{commath}
\usepackage{times}
\usepackage{bm} 
\usepackage{balance}
\usepackage{hyperref}
\usepackage{mathtools}
\usepackage{stmaryrd}
\usepackage{tabulary}
\usepackage{xcolor}
\usepackage{graphicx}
\usepackage{txfonts}
\usepackage{orcidlink}

\usepackage{afterpage}
\usepackage{multicol}
\newsavebox{\shortpagebox}

\makeatletter
\newcommand{\shortpage}[1]{\par
\setbox\shortpagebox=\vbox{\strut #1\par}\afterpage{\onecolumn
\begin{multicols}{2}
\unvbox\AP@partial
\end{multicols}}\unvbox\shortpagebox
\par}
\makeatother

\makeatletter
\AtBeginDocument{%
  \renewcommand\makeLineNumber{}%
  \let\linenumbers\relax
}
\makeatother

\hypersetup{colorlinks=true, linkcolor=blue, citecolor=blue, filecolor=blue, urlcolor=blue}

\defcitealias{Tep2022}{T22}

\usepackage{acronym}
\newacro{BL}{Balescu--Lenard}

\newcommand{\p}{\partial}
\newcommand{\sgn}{\mathrm{sgn}}

\newcommand{\bnab}{\boldsymbol{\nabla}}
\newcommand{\eqdef}{\overset{\mathrm{def}}{=\joinrel=}}

\newcommand{\re}{\mathrm{e}}

\newcommand{\rc}{\mathrm{c}}

\newcommand{\ra}{\mathrm{a}}
\newcommand{\rp}{\mathrm{p}}

\newcommand{\rg}{\mathrm{g}}
\newcommand{\rd}{{\mathrm{d}}}

\newcommand{\br}{\boldsymbol{r}}
\newcommand{\bv}{\boldsymbol{v}}

\newcommand{\bx}{\boldsymbol{x}}

\newcommand{\bJ}{\mathbf{J}}

\newcommand{\Lz}{L_z}

\newcommand{\btheta}{\boldsymbol{\theta}}

\newcommand{\bk}{\boldsymbol{k}}
\newcommand{\bOmega}{\boldsymbol{\Omega}}

\newcommand{\rM}{\mathrm{M}}
\newcommand{\bM}{\mathbf{M}}

\newcommand{\anm}{a_n^m}

\newcommand{\Pnm}{P_n^{|m|}}
\newcommand{\Plm}{P_l^{|m|}}

\usepackage{soul} \usepackage{xcolor}
\definecolor{aquamarine}{rgb}{0.5, 1.0, 0.83}

\DeclareRobustCommand{\kt}[1]{{\sethlcolor{green}\hl{#1}}}

\definecolor{suggcol}{rgb}{0.70,0.00,0.10}
\DeclareRobustCommand{\sugg}[1]{{ \color{black}#1}}
\DeclareRobustCommand{\suggm}[1]{{ \color{black}#1}}

\begin{document}

\title{Global linear response of  thin stellar and gaseous galactic discs}

\titlerunning{Coupled linear response of galaxies}

\authorrunning{K. Tep \& C. Pichon}

\author{
Kerwann~Tep\inst{1}\orcidlink{0009-0002-8012-4048}
\and
Christophe~Pichon\inst{2,3}\corrauth{\href{mailto:pichon@iap.fr}{pichon@iap.fr}} \orcidlink{0000-0003-0695-6735}
}

\institute{
Observatoire Astronomique de Strasbourg, CNRS UMR 7550, 11 rue de l’Universit\'e, F-67000 Strasbourg, France 
\and
Institut d'Astrophysique de Paris, CNRS and Sorbonne Universit\'e, UMR 7095, 98 bis Boulevard Arago, F-75014 Paris, France
\and
Kyung Hee University, Dept. of Astronomy \& Space Science, Yongin-shi, Gyeonggi-do 17104, Republic of Korea
}

\date{\sugg{Received ; accepted }}

\abstract{
We extend the Kalnajs matrix method to compute the global linear response of live razor-thin gaseous and stellar discs embedded in a static dark-matter halo. The method yields a global dispersion relation for the coupled system, recovers published modes of isolated gaseous and stellar discs, and reduces to the local \sugg{star--gas} dispersion relation in the tightly wound, cold limit. We apply it to a \sugg{Kuzmin--Toomre} disc model in a Plummer halo, calculating growth rates and mode structures across a range of stellar, gas and halo mass fractions, and examining the stellar phase-space response.
For the adopted model parameters, no growing modes \sugg{with azimuthal numbers $0\le m\le 5$} are found once the disc contributes less than 40 per cent of the total mass. At fixed total disc mass and stellar distribution-function shape, transferring mass from the colder gas to the stars stabilises the system and broadens the ${m=2}$ modes. The gas and stellar ${m=2}$ responses are weakly wound and nearly in phase, while the azimuthal number of the dominant mode increases with the halo mass fraction.
These results underscore the role of global multi-component self-gravity in shaping the morphology and winding of gaseous spiral wakes.
}


\maketitle

\section{Introduction}
\label{sec:intro}

In the literature, the global linear responses of collisionless stellar discs and gaseous fluids have generally been studied separately, building on foundational single-component stability criteria \citep{Toomre1964}. Local \sugg{modal analyses that account for the gaseous component \citep{Bertin1989a,Bertin1989b} are a notable exception.} 
This separation is limiting: stars and gas share a potential well and both contribute to the system's self-gravity, so the true spiral-mode structure is intrinsically coupled, as demonstrated by two-fluid gravitational-instability models \citetext{\citealp{Jog1984a,Jog1984b,Bertin1988,Romeo1992,Rafikov2001,Orlova2002}\sugg{; \citealp{Bertin2006,Kim2007}}}. Local dispersion relations based on the tightly wound WKB approximation \citep{LinShu1964} show that interactions between the components alter stability thresholds relative to isolated discs. However, local treatments and simplified effective-stability criteria \sugg{\citep{Wang1994,Romeo2011}} often fail to capture the long-range nature of global gravitational instabilities, and cannot predict the geometry responsible for coherent gas compression.

Understanding the coupled gas and stellar spiral response is important because the spatial correlation between active star-forming regions and galactic spiral arms points to large-scale gas compression as a driver of star formation \sugg{\citep{Roberts1969}}. In particular, the phase shift between the stellar gravitational potential and gaseous density response determines the locations and strengths of hydrodynamic shocks, thereby influencing molecular-cloud condensation \citep{Elmegreen1995,Bonnell2006,Gusev2014}.
The global spiral response is shaped by transient amplification of sheared waves in differentially rotating discs \citep{Goldreich1965,Julian1966}, later named swing amplification \citep{Toomre1981}, and by the excitation of density waves at resonances \citep{Goldreich1978}; see also \citet{Hegade2026} for a recent account of \sugg{swing amplification in star--gas discs}.

To address this gap, we extend the exact matrix method for collisionless stellar discs \citep{Kalnajs1971,Kalnajs1977}, based on standard kinetic equations and tailored basis expansions \citep{Jalali2005,Jalali2007,BinneyTremaine2008,Jalali2008,Jalali2010,Fouvry2015b}.
This approach complements existing global modal techniques \citep{Vauterin1996,BertinLin1996} and multi-component integral methods \sugg{\citep{Weinberg1998}}. We apply it to a simple galaxy comprising a static dark-matter halo and live razor-thin stellar and gaseous discs, and quantify pattern speeds, growth rates, mode widths and angular dephasing across a range of stellar, gas and halo mass fractions.

The paper is \sugg{organised} as follows. 
Section~\ref{sec:gravity_thin_disk}  
details the self-gravitating thin-disc systems, briefly reviewing the individual linear responses of gas and stellar discs before calculating the total coupled response. We validate the matrix method against well-known unstable modes of the isolated gas and stellar discs. We also recover the local dispersion relations in the WKB limit for cold discs.
Section~\ref{sec:application} applies these derivations to a disc-halo model to evaluate the impact of varying mass fractions.
Section~\ref{sec:discussion} \sugg{summarises our findings} and discusses future  prospects.

\section{Self-gravitating thin-disc systems}
\label{sec:gravity_thin_disk}

This section derives the joint linear response of a razor-thin, two-component disc of gas and stars embedded in a static dark matter halo. We assume that the gaseous and stellar populations interact solely through their mutual self-gravity, while treating the dark matter halo as a fixed external potential. 
We first review the response functions of the isolated components, then derive the total response of the gravitationally coupled system. Finally, we determine the asymptotic behaviour of the joint response in the tightly wound (WKB) limit for cold discs.

\subsection{Response of the gas}
\label{sec:response_gas}

We first compute the linear response of the gas disc, which responds to the gravitational potentials of the stellar disc and dark halo.
Following \citet{Aoki1979}, consider a gas disc with surface density $\Sigma(R,\phi,t)$, potential $\psi(R,\phi,t)$ (generated by the gas disc, stellar disc and dark matter halo), velocity field $\bv(R,\phi,t)$, and pressure $P(R,\phi,t)$. Their evolution is governed by the continuity and Euler equations:
\begin{subequations}
\label{eq:gas_continuity_euler}
\begin{align}
&\frac{\p \Sigma}{\p t} + \bnab \cdot (\Sigma \bv) = 0, \\
& \frac{\p \bv}{\p t} + (\bv \cdot \bnab) \bv = -\frac{\bnab P}{\Sigma} - \bnab \psi.
\end{align}
\end{subequations}
Following the standard procedure, we linearise these equations by letting $\Sigma = \Sigma_{\rg} + \delta \Sigma$, $\psi = \psi_0 + \delta \psi$, $v_R = 0 + \delta v_R$, $v_{\phi} = R \Omega_{\rg}(R) + \delta v_{\phi}$, and $P = P_{\rg} + \delta P$, with
\begin{align}
\label{eq:Omegag}
\Omega_{\rg}^2=\frac{1}{R}\bigg[\frac{\rd \psi_0}{\rd R} + \frac{1}{\Sigma_{\rg}}\frac{\rd P_{\rg}}{\rd R}\bigg].
\end{align}
The equilibrium density $\Sigma_{\rg}$ is given by equation~\eqref{eq:psi_sigma_g}, whereas the equilibrium potential $\psi_0$ is the total potential felt by the disc, sourced by the gas, stars and dark halo (see equations~\eqref{eq:psi_sigma_d} and~\eqref{eq:psi_sigma_h}).
Here, $\delta \Sigma$ is the perturbation to the gas surface density, while $\delta \psi$ is the combined potential perturbation from the gas and stellar discs.
 We shall also assume that the gas is a polytrope. We now consider the bi-orthogonal basis
\begin{subequations}
\begin{align}
\Sigma_n^m(R,\phi) &= \mathcal{D}_n^{m}(R) \,e^{i m \phi},\\
\psi_n^m(R,\phi) &= \mathcal{U}_n^{m}(R) \,e^{i m \phi},
\end{align}
\end{subequations}
and we decompose the gas components as
\begin{subequations}
\begin{align}
\delta \Sigma(R,\phi,t) &= \sum_{n \ell} a_{n\ell}^{\rm g}(t)\Sigma_n^{\ell}(R,\phi)
= \sum_{n \ell} a_{n\ell}^{\rm g}(t)\mathcal{D}_n^{\ell}(R) \,e^{i \ell \phi},\\
\suggm{\delta \psi_{\rm g}}(R,\phi,t) &= \sum_{n \ell} a_{n\ell}^{\rm g}(t)\psi_n^{\ell}(R,\phi)
= \sum_{n \ell} a_{n\ell}^{\rm g}(t)\mathcal{U}_n^{\ell}(R) \,e^{i \ell \phi}.
\end{align}
\end{subequations}
We use the same decomposition for the stellar component, with coefficients $a_{n\ell}^{\star}(t)$. \sugg{The total potential perturbation is then $\delta\psi=\delta\psi_{\rm g}+\delta\psi_{\star}$.} After a lengthy calculation, detailed in Appendix~\ref{app:matrix_gas}, we obtain a matrix equation of the form
\begin{align}
\label{eq:response_gas_with_stars}
  \widehat{\mathbf{a}}_{\rm g} &=\mathbf{M}_{\rm g} \cdot \widehat{\mathbf{a}}_{\rm g} +\mathbf{L}_{\rm g}\cdot   \widehat{\mathbf{a}}_{\star},
\end{align}
where $\widehat{\mathbf{a}}_{\rm g}=(\widehat{a}_p^{\rm g})_p=(\widehat{a}_{pm}^{\rm g})_p$,  $\widehat{\mathbf{a}}_{\star}=(\widehat{a}_p^{\star})_p=(\widehat{a}_{pm}^{\star})_p$, $\mathbf{L}_{\rm g}=(\mathrm{L}^{\rm g}_{pq})_{pq}$ and $\mathbf{M}_{\rm g}=(\mathrm{M}^{\rm g}_{pq})_{pq}$ for a given $m \in \mathbb{Z}$. Here, the hat notation stands for the Fourier transform in time, while axisymmetry \sugg{makes} it possible to isolate the contribution from the azimuthal number $m$. If we neglect the contribution from the stellar disc, setting $\widehat{\mathbf{a}}_{\star}=\mathbf{0}$, equation~\eqref{eq:response_gas_with_stars} reduces to the well-known response-matrix equation, and $\mathbf{M}_{\rm g}$ is the gas response matrix.
Our implementation recovers the modes identified by \citet{Aoki1979} (see Appendix~\ref{app:matrix_validation_gas}).

\subsection{Response of the stars}
\label{sec:response_stars}

We next compute the linear response of the stellar disc, which responds to the gravitational potentials of the gas disc and dark halo.
To do so, we consider the \sugg{collisionless} Boltzmann equation for the stellar distribution function (DF):
\begin{align}
\label{eq:boltzmann_eq}
\frac{\p F}{\p t} + [F, H] = 0.
\end{align}
We linearise this equation by letting $F=F_0 + \delta F$ and $H = H_0 + \delta \psi$, where $\delta \psi$ contains the total response from the stars (self-response) and the gas (external response). Axisymmetry allows us to decouple the contributions for each azimuthal number. Using the same basis expansion as in Section~\ref{sec:response_gas}, we obtain the matrix equation
\begin{align}
\label{eq:H_star}
  \widehat{\mathbf{a}}_{\star} &=\mathbf{M}_{\star}  \cdot \widehat{\mathbf{a}}_{\rm g} +\mathbf{M}_{\star}  \cdot \widehat{\mathbf{a}}_{\star},
\end{align}
where the hat notation denotes the same Fourier transform. We refer to Appendix~\ref{app:matrix_stars} for the  full derivation\sugg{, and to Appendix~\ref{app:matrix_stars_implementation} for its implementation for DFs that are even or odd in $L_z$}. Thus, $\mathbf{M}_{\star}$ is the stellar-disc response matrix. The star-only case is obtained by setting $\widehat{\mathbf{a}}_{\rm g}=\mathbf{0}$.
Our implementation predicts complex frequencies and mode shapes for the fully rotating Miyamoto DF that agree with those obtained by \citet{Pichon1997} (without a boundary integral) and by \citet{Jalali2005} \sugg{and} \citet{Polyachenko2026} (with the boundary integral; see Appendix~\ref{app:matrix_validation_stars}).

\subsection{Coupled response}
\label{sec:response_coupled}

Following \citet{Weinberg1998},
we can now compute the linear response of the coupled system.
Indeed, by making use of the common basis expansion of the perturbations in Sections~\ref{sec:response_gas} and \ref{sec:response_stars}, we have obtained a set of coupled matrix equations
\begin{subequations}
\begin{align}
  \widehat{\mathbf{a}}_{\rm g} &=\mathbf{M}_{\rm g}  \cdot \widehat{\mathbf{a}}_{\rm g} +\mathbf{L}_{\rm g}\cdot   \widehat{\mathbf{a}}_{\star},\\
  \widehat{\mathbf{a}}_{\star} &=\mathbf{M}_{\star}  \cdot \widehat{\mathbf{a}}_{\rm g} +\mathbf{M}_{\star}  \cdot \widehat{\mathbf{a}}_{\star}. 
\end{align}
\end{subequations}
We may rewrite these relations in the form of a unique matrix equation
\begin{align}
\begin{bmatrix}
 \widehat{\mathbf{a}}_{\rm g}\\
 \widehat{\mathbf{a}}_{\star}
\end{bmatrix}
& =  \begin{bmatrix}
\mathbf{M}_{\rm g}   &\mathbf{L}_{\rm g}  \\
\mathbf{M}_{\star}& \mathbf{M}_{\star}  
\end{bmatrix}
\begin{bmatrix}
 \widehat{\mathbf{a}}_{\rm g}\\
 \widehat{\mathbf{a}}_{\star}
\end{bmatrix}
= \bM
 \begin{bmatrix}
 \widehat{\mathbf{a}}_{\rm g}\\
 \widehat{\mathbf{a}}_{\star}
\end{bmatrix}
.
\end{align}
We can then look for the modes of the system by solving the equation
for $\omega$
\begin{align}
\label{eq:det_coupled}
\det [\mathbf{I}-\mathbf{M}(\omega)]&=
\det  \begin{bmatrix}
\mathbf{I}-\mathbf{M}_{\rm g}(\omega)   &-\mathbf{L}_{\rm g}(\omega)  \\
-\mathbf{M}_{\star}(\omega)& \mathbf{I}-\mathbf{M}_{\star}(\omega)  
\end{bmatrix} \notag \\
& = \det \big[\mathbf{I}-(\mathbf{M}_{\rm g}+\mathbf{M}_{\star}) + \mathbf{P}_{\rm g}\, \mathbf{M}_{\star}\big]
=0,
\end{align}
where $\mathbf{P}_{\rm g}$ is the pressure component defined in equation~\eqref{eq:P_L_stars} of Appendix~\ref{app:matrix_gas}. \sugg{The last equality uses the fact that $\mathbf{M}_{\star}$ commutes with $\mathbf{I}-\mathbf{M}_{\star}$ (Appendix~\ref{app:wkb_stellar_gas}).} 
If we instead model the gas as an effective stellar disc, the dispersion relation becomes
\begin{align}
\det [\mathbf{I}-\mathbf{M}(\omega)]&=
\det  \begin{bmatrix}
\mathbf{I}-\mathbf{M}_{1}(\omega)   &-\mathbf{M}_{1}(\omega)  \\
-\mathbf{M}_{2}(\omega)& \mathbf{I}-\mathbf{M}_{2}(\omega)  
\end{bmatrix} \notag\\
&=\det \left[\mathbf{I}-(\mathbf{M}_{1} +\mathbf{M}_{2}) \right]
=0
.
\end{align}
\sugg{Here, $\mathbf{M}_{1}$ and $\mathbf{M}_{2}$ are the response matrices of the two stellar-like components.} This is equivalent to treating the system as a single-component disc with a total DF equal to the sum of the two component DFs\footnote{\sugg{For a system with $K$ stellar-like components, the dispersion relation generalises to $\det \big[\mathbf{I}-\sum_{i=1}^K \mathbf{M}_{i}\big]=0$. For a pressure-supported gas disc coupled to $K$ stellar discs, it becomes $\det \big[\mathbf{I}-(\mathbf{M}_{\rm g}+\sum_{i=1}^K \mathbf{M}_{\star,i}) + \mathbf{P}_{\rm g}\sum_{i=1}^K \mathbf{M}_{\star,i}\big]=0$ (cf.\ the local multi-component criteria of \citealt{Rafikov2001} and \citealt{Romeo2013}).}}. It therefore omits the pressure cross-term $\mathbf{P}_{\rm g}\,\mathbf{M}_{\star}$ arising from the gas component.

Finally, if we truncate the basis expansion at $\suggm{n_{\max}}$ radial elements, then the total response matrix will have size $\suggm{2n_{\max} \times 2n_{\max}}$. 
The shape of the modes can then be calculated by considering the associated eigenvector $[\widehat{\mathbf{a}}_{\rm g}\ ; \
 \widehat{\mathbf{a}}_{\star}]$, and plotting the surface density functions
\begin{subequations}
 \label{eq:modes_gas_stars_shape}
 \begin{align}
 \delta \Sigma_{\rm gas}(R,\phi) &
= \sum_{n} |\widehat{a}_{n}^{\rm g}|\,\mathcal{D}_n^m(R) \cos\big(m \phi + \arg[\widehat{a}_{n}^{\rm g}]\big),\\
  \delta  \Sigma_{\rm stars}(R,\phi) &=
\sum_{n} |\widehat{a}_{n}^{\star}|\,\mathcal{D}_n^m(R) \cos\big(m \phi + \arg[\widehat{a}_{n}^{\star}]\big).
 \end{align}
 \end{subequations}

 \iffalse 
 \subsection{ Relative phase of the spiral structures}

 We can quantify the angular shift between the gas and stellar modes, ${\mathcal{A} \!\in\! [-1,1]}$ for $m\neq 0$\footnote{In the case $m=0$, we replace $\suggm{\widehat{\mathbf{a}}_{\rm g}}$ and $\suggm{\widehat{\mathbf{a}}_{\star}}$ by their real parts.} \begin{align}
 \label{eq:ang_overlap}
\mathcal{A} = \frac{\sum_n |\widehat{a}_{n} \widehat{b}_{n}| \cos\big(\!\arg \widehat{a}_{n} - \arg \widehat{b}_{n} \big)} {\sum_n |\widehat{a}_{n} \widehat{b}_{n}|}.
 \end{align}
We refer to Appendix~\ref{app:compute_ratio} for the details of the calculation. We can  show from equations~\eqref{eq:modes_gas_stars_shape} that \begin{align}
  \delta \Sigma_{\rm gas} (R,\phi+\Delta \phi )=   \delta \Sigma_{\rm stars} (R,\phi ) \, \Rightarrow \,  \mathcal{A}=\cos (m \,\Delta \phi)&.
\end{align}
Therefore, we obtain an estimator for the angular dephasing between the gas and stellar modes for the azimuthal number $m\neq0$:
\begin{align}
\label{eq:delta_phi}
\Delta \phi=\frac{\cos^{-1} (\mathcal{A} )}{m} .
\end{align}
\begin{align}
|\mathcal{R}|&=1  \Leftrightarrow \widehat{\mathbf{a}} \propto \widehat{\mathbf{b}},\\
|\mathcal{A}|&=1  \Leftrightarrow \forall n,\, \arg \widehat{a}_{n} - \arg \widehat{b}_{n} \in \{0,\pi\} \quad (\mathrm{mod} \, 2\pi)
\end{align}
\fi

\subsection{The tightly wound cold epicyclic spiral limit}
\label{sec:wkb_limit}

In the previous sections, we derived dispersion relations for the gaseous disc, the stellar disc and the coupled gas-star system. These relations require few assumptions beyond the linear-perturbation regime and are strictly global, thereby capturing the long-range nature of the gravitational interaction.
\sugg{Earlier} dispersion relations were local \citep[e.g.,][]{Jog1984b,Rafikov2001}, relying on the tightly wound WKB approximation in the cold-disc limit. \sugg{Here, the cold-disc limit means that the sound speed and radial velocity dispersion are small compared with the circular velocity, so that the gas and stars share the same rotation, while $k\sigma_R/\kappa$ may remain finite.} These local relations should emerge as an asymptotic limit of the exact matrix dispersion relations.
We show in Appendix~\ref{app:wkb_limit} that the global dispersion relation we just obtained reduces to the well-known local dispersion relation
\begin{align}
\frac{2\pi G |k| \Sigma_{\rm g} }{\kappa^2-{\widetilde {\omega}}^2+c^2 k^2}+\frac{2\pi G |k|\Sigma_{\star}  \mathcal{F}}{\kappa^2-{\widetilde {\omega}}^2} 
  =1,
\end{align}
where $\mathcal{F}$ is the reduction factor of the stellar component, see \sugg{equation}~\eqref{eq:defF}.

\section{Application to a gas-star model}
\label{sec:application}

\subsection{The disc-halo model}
\label{sec:model}

We consider a system containing a gas disc, a stellar disc and a dark matter halo.
The gas and stellar discs are modelled as \sugg{Kuzmin--Toomre} thin discs\sugg{ \citep{Kuzmin1956,Toomre1963}}, while the dark matter halo is modelled as a Plummer sphere\sugg{ \citep{Plummer1911}}. The potential $\psi_{\rm g}$ (respectively, $\psi_{\star}$) and surface density $\Sigma_{\rm g}$ (respectively, $\Sigma_{\star}$) of the gas (respectively, stellar) disc are
\begin{subequations}
\label{eq:psi_sigma_d}
\begin{align}
\psi_{\rm g}(R)&=-\frac{G M_{\rm g}}{(R^2+a^2)^{1/2}}\quad;\quad
\Sigma_{\rm g}(R)=\frac{M_{\rm g} }{2 \pi}\frac{a}{(R^2+a^2)^{3/2}}, \label{eq:psi_sigma_g} \\
\psi_{\star}(R)&=-\frac{G M_{\star}}{(R^2+a^2)^{1/2}}\quad;\quad
\Sigma_{\star}(R)=\frac{M_{\star} }{2 \pi}\frac{a}{(R^2+a^2)^{3/2}},
\end{align}
\end{subequations}
where $M_{\rm g}$ and $M_{\star}$ are the total gas and stellar disc masses, respectively, and $a$ is the common disc scale length.
Then, the dark matter halo on the galactic plane generates the potential
\begin{align}
\label{eq:psi_sigma_h}
\psi_{\rm h}(R)&=-\frac{G M_{\rm h}}{(R^2+a^2)^{1/2}}, \end{align}
where  $M_{\rm h}$ is the total mass of the dark matter halo. Note that we chose the same scale length $a$ for all components to simplify the analysis presented in this work. 
The gas and stellar components are coupled through the total gravitational potential.
Finally, we define the total mass, $M=M_{\star}+M_{\rm g}+M_{\rm h}$, and the baryonic mass, $M_{\rm d}=M_{\star}+M_{\rm g}$. The stellar mass fraction of the disc, $f_{\star}^{\rd}$, and the disc mass fraction, $f_{\rd}$, are then
\begin{align}
f_{\star}^{\rd} = \frac{M_{\star}}{M_{\rm g}+M_{\star}} =  \frac{M_{\star}}{M_{\rm d} }\quad;\quad
f_{\rd} = \frac{M_{\rm g}+M_{\star} }{M_{\rm g}+M_{\star}  + M_{\rm h}} = \frac{M_{\rm d}}{M}.
\end{align}
In this paper, we fix the total mass (gas + stars + dark matter) $M$, which in turn fixes the total potential $\psi_0$.

We assume that the gas disc follows a polytropic equation of state, $P_{\rm g}=\gamma \Sigma_{\rm g}^{\Gamma}$, with $\Gamma=4/3$. We define the parameter $\varepsilon_0 \in [0,1]$ by
\begin{align}
\label{eq:def_eps0}
\varepsilon_0 =\frac{4a \gamma}{G M} \left(\frac{M}{2 \pi a^2}\right)^{1/3}. \end{align}
Physically, $\varepsilon_0$ is a proxy for the strength of gas pressure relative to gravity. We refer to Appendix~\ref{app:def_epsilon} for further discussion.
In particular, the angular frequency of the gas disc can be written as
\begin{align}
\Omega_{\rm g}^2(R)=  \frac{G M}{(R^2+a^2)^{3/2}} \big[1 - f_{\rm g}^{1/3} \varepsilon_0\big],
\end{align}
where $f_{\rm g}=(1-f_{\star}^{\rd})f_{\rd}$ is the total gas mass fraction.
This quantity is non-negative for any $\varepsilon_0 \in [0,1]$ and $f_{\rm g}\in [0,1]$, so a physically accessible equilibrium always exists for the gas disc.

\begin{figure}
\centering
\includegraphics[width=0.99 \columnwidth]{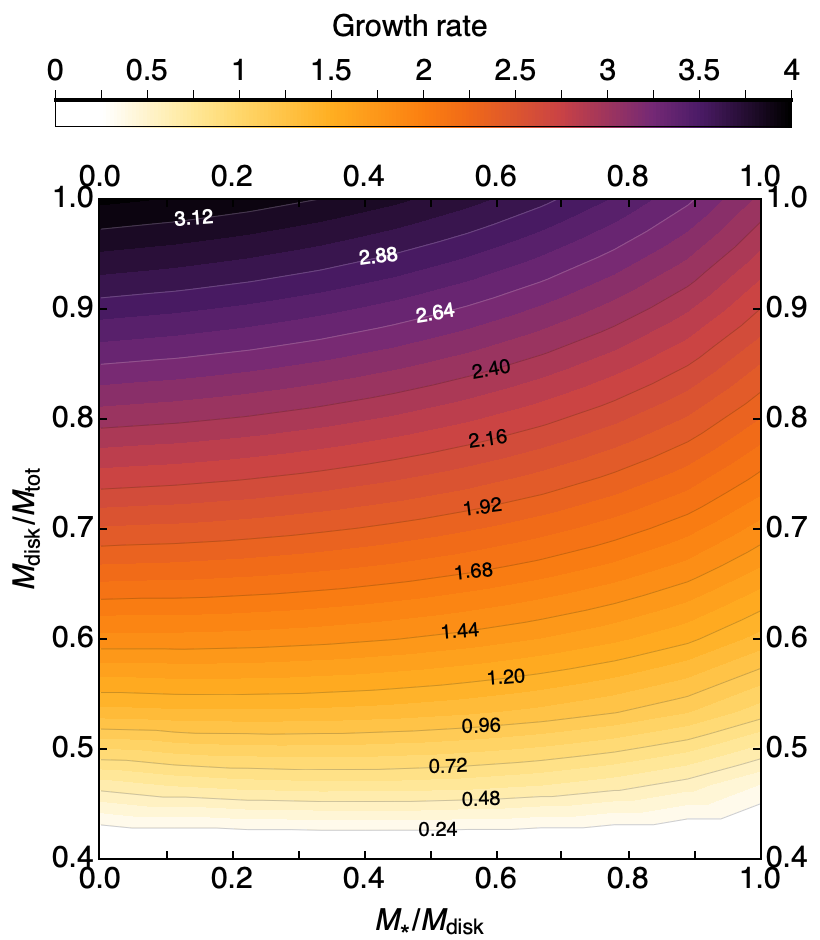}
\caption{Sampling of the maximum growth rate of the $m=2$ density mode
in the $(f_{\star}^{\rd},f_{\rd})$ space for the rotating system with parameters given in Table~\ref{table:parameters}. Darker colours correspond to higher growth rates. \sugg{The horizontal and vertical axes show $f_{\star}^{\rd}=M_{\star}/M_{\rm disk}$ and $f_{\rd}=M_{\rm disk}/M_{\rm tot}$, respectively, and growth rates are in units of $(GM/a^3)^{1/2}$.}
The dark halo tends to stabilise the system, whereas a larger gas fraction appears to destabilise it.
}
\label{fig:GR_ang_m_2_rot}
\end{figure}

\begin{figure*}
\centering
\includegraphics[width=0.9 \textwidth]{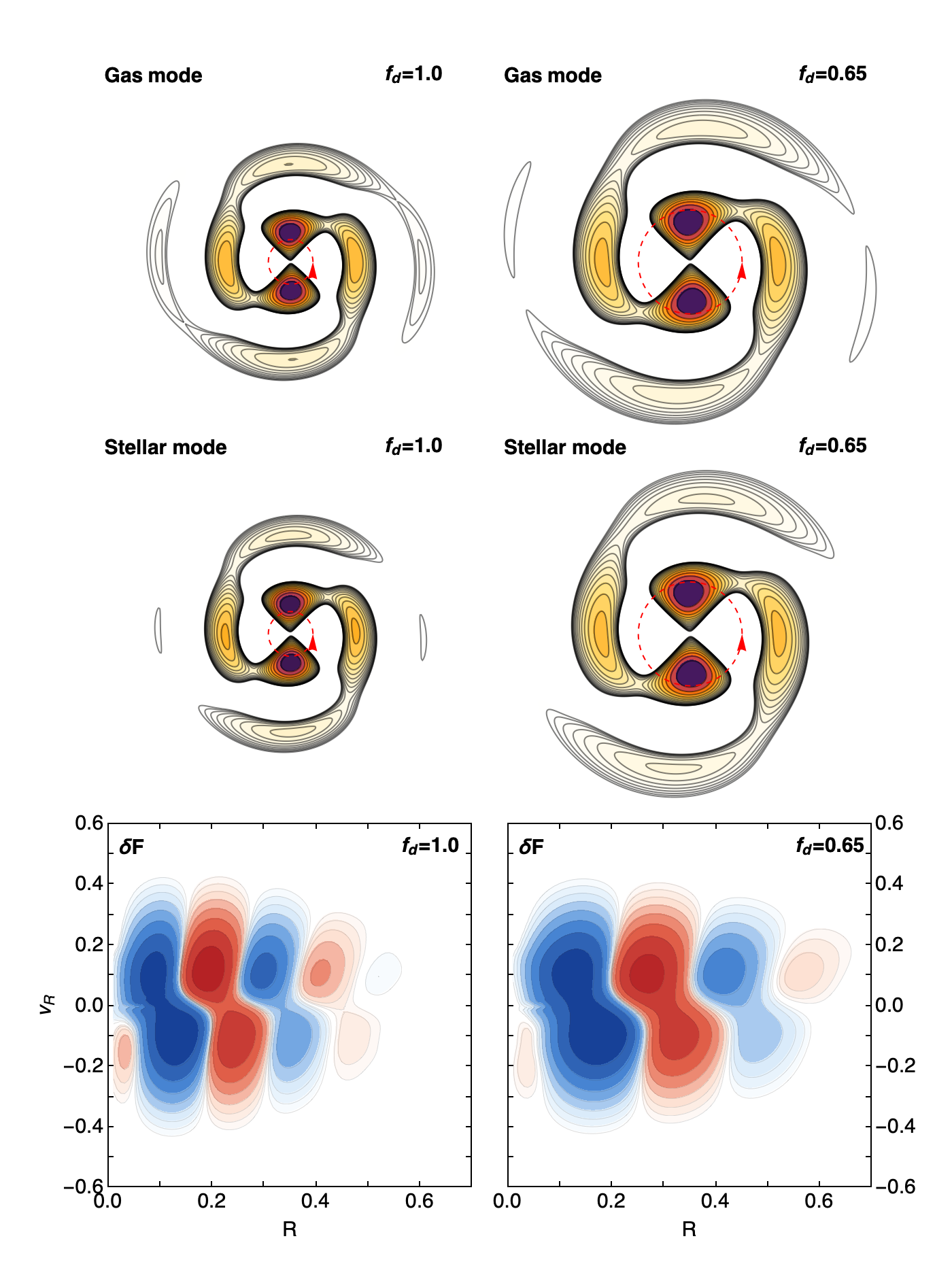}
\caption{Normalised density modes for the gas component (top panels) and the stellar component (middle panels), with equal stellar and gas masses, $f_{\star}^{\rd}=0.5$. The contour lines are logarithmically spaced.
The red dashed line marks the corotation radius, and the arrow indicates the direction of rotation. The bottom panels show the associated DF response, $\delta F$, in $(R,v_R)$ along the $\phi=0$ direction (equation~\sugg{\ref{eq:dF_mode_RvR}}). Red and blue indicate positive and negative values, respectively; white indicates zero response. The left panels show a system without a dark halo ($f_{\rd}=1.0$, $\omega=1.91 + 3.03 i$), while the right panels show a system with a substantial dark-halo fraction ($f_{\rd}=0.65$, $\omega=1.89 + 1.66i$). The angular shifts are $\Delta \phi=0.48^{\circ}$ for $f_{\rd}=1.0$ and $\Delta \phi=0.30^{\circ}$ for $f_{\rd}=0.65$.
}
\label{fig:mode_shape_m_2_rot}
\end{figure*}

\begin{figure*}
\centering
\includegraphics[width=0.95 \textwidth]{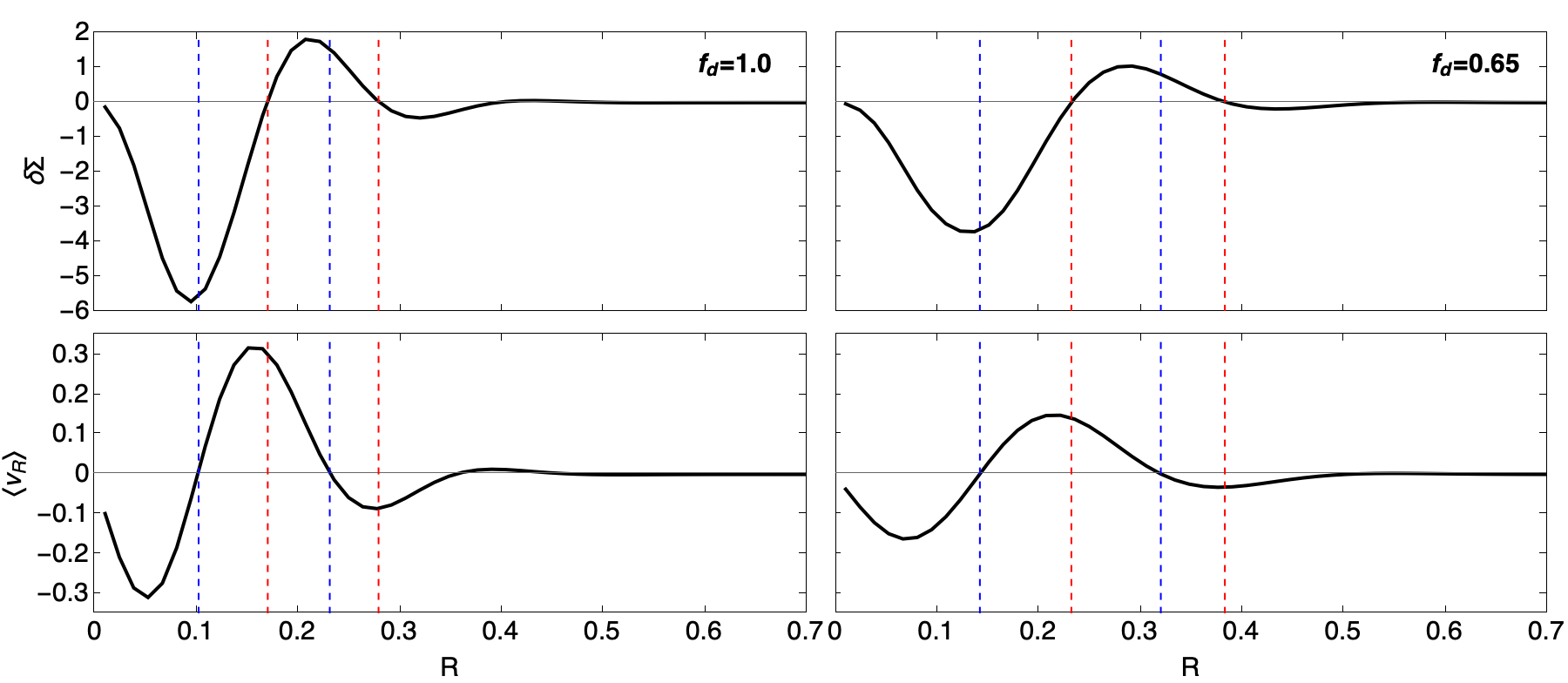}
\caption{Stellar density response $\delta \Sigma_{\star}$ and radial velocity response $\langle v_R \rangle$ associated with the modes shown in Figure~\ref{fig:mode_shape_m_2_rot}. As in the bottom panels of that figure, we show the radial dependence along the $\phi=0$ slice. The red dashed lines mark radii where $\suggm{\delta \Sigma_{\star}}$ vanishes, while the blue dashed lines mark radii where $\langle v_R\rangle=0$.
}
\label{fig:dSigma_vR_m_2_rot}
\end{figure*}

Following the calculation in Appendix~\ref{app:star_df_even}, the even component of the stellar-disc DF is
\begin{align}
F_{m_{\rM}}(E,\Lz)\!=\! \frac{f_{\star} M }{G M  a } \frac{\!2m_{\mathrm{M}}\!+\!3\!}{4\pi^2} \mathcal{E}^{2m_{\rM}+2} {}_2 F_1\!\left(\!-m_{\mathrm{M}},\!-2\!-\!2m_{\mathrm{M}},\frac{1}{2},\!\frac{\mathcal{L}_z^2}{2 \mathcal{E}}\right),
\end{align}
where we defined the reduced energy $\mathcal{E}=-a  E/(GM )$, the reduced angular momentum $\mathcal{L}_z=L_z/\sqrt{GM a }$ and the total mass fraction of the stars $f_{\star}=f_{\star}^{\rd} f_{\rd}$.
Since realistic discs have non-zero net rotation, we add a contribution from an odd DF. We consider a rotation curve proportional to the circular velocity in the disc's centrifugal equilibrium:
\begin{align}
\langle v_{\phi} \rangle(R) = \alpha_{\rM} \sqrt{GM } \frac{R}{(R^2+a ^2)^{3/4}},
\end{align}
where $\alpha_{\rM}$ is a dimensionless parameter. Following Appendix~\ref{app:star_df_odd}, the odd component of the stellar-disc DF is
\begin{align}
F_{\alpha_{\rM}}(E,\Lz)
&=
\frac{f_{\star} \alpha_{\rM} M }{ GM a }  \frac{ (4m_{\rM}+7)(4m_{\rM}+9)}{16\pi^2}\,\mathcal{E}^{2m_{\rM}+5/2} \mathcal{L}_z\notag\\
&\times  {}_2 F_1\!\left(-m_{\rM},-\frac{5}{2}-2m_{\rM},\frac{3}{2},\frac{\mathcal{L}_z^2}{2 \mathcal{E}}\right).
\end{align}
We show  in Figure~\ref{fig:alpha_max} how the maximum value for  $\alpha_{\rM}$, $\alpha_{\rM}^{\max}$, depends on $m_{\rM}$. 

It is also useful to compare the average angular momentum $\langle \Lz \rangle$ (see Appendix~\ref{app:star_df_odd} for its calculation) for ${\alpha_{\rM}=\alpha_{\rM}^{\max}}$ with that of the \sugg{fully} rotating disc\footnote{This corresponds to the Lynden-Bell daemon parameterisation with $\alpha=1$.}. For ${m_{\rM}=30}$, we obtain
\begin{align}
\langle \Lz \rangle_{\rm M} = 1.53383 \sqrt{G M a}\quad;\quad
\langle \Lz \rangle_{+} = 1.55504 \sqrt{G M a}.
\end{align}

\subsection{Impact of the mass fractions}
\label{sec:impact_gas}

In this section, we illustrate the calculation of the coupled response by considering a system with the parameters given in Table~\ref{table:parameters}. 
\begin{table}[h!]
\tiny
\centering
\begin{tabular}{|c|c|c|}
\hline
Parameter & Role & Value \\
\hline
\hline
 $\varepsilon_0$   & Pressure strength  &  $0.05$  \\
  $\Gamma$   & Polytropic exponent   &  $4/3$  \\
$m_{\rm M}$  & Anisotropy index   &  $30$   \\
 $\alpha_{\rm M}$ & Rotation  parameter &  $\alpha_{\rm M}^{\max} $ \\
$m$  & Azimuthal number   &  0 -- 5 \\
$n_{\max}$  & Radial basis cutoff   &  45 \\ $r_{\rm b}$  & Basis scale length   &  $a$   \\
$k_{1,\max}$  & Resonance cutoff  &  10   \\
\hline
\end{tabular}
\vspace{1mm}
\caption{Parameters used to compute the linear response of the coupled disc. We set $G=M=a=1$\sugg{, so that frequencies and growth rates are in units of $(GM/a^3)^{1/2}$ and lengths in units of $a$}.
}
\label{table:parameters}
\end{table}

\begin{figure}
\centering
\includegraphics[width=0.95 \columnwidth]{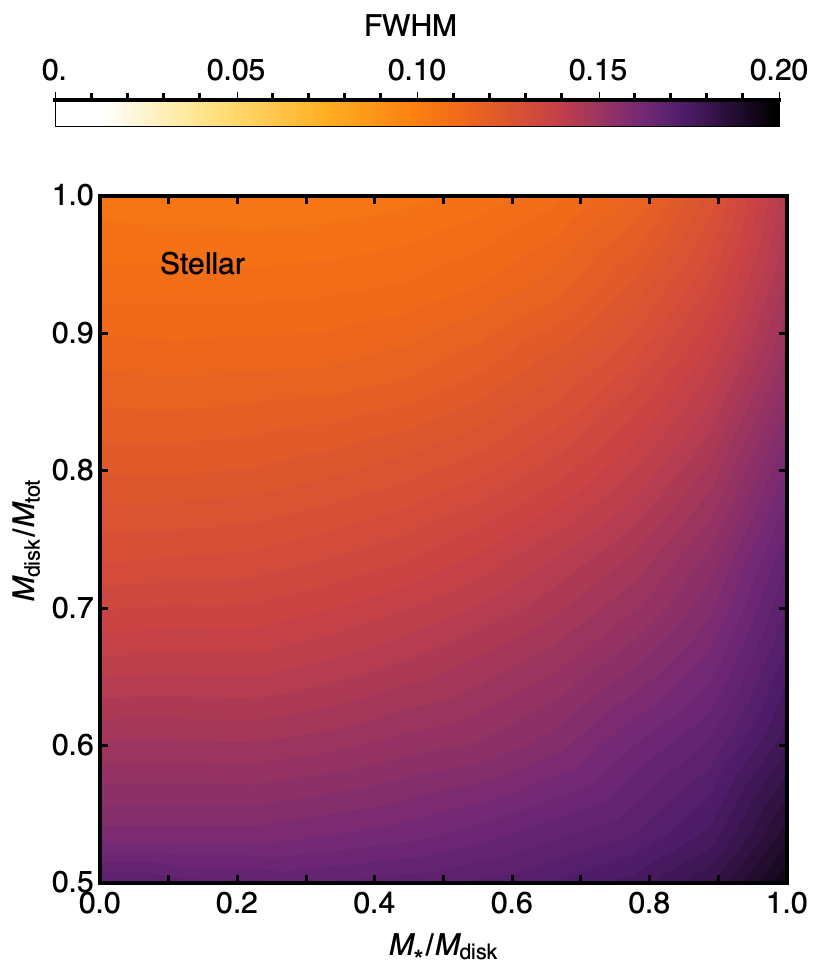}
\caption{FWHM as a function of the mass fractions for the stellar modes. An increase in FWHM corresponds to a stabilisation of the disc. Furthermore, we observe that the gas and stellar modes have similar FWHMs, with a typical relative difference between 2\% in most of the parameter space that goes to 10\% near the stellar-only disc limit.
}
\label{fig:mode_armwidth_m_2_all}
\end{figure}

\sugg{As an example,} consider a gas disc that is dynamically colder than the stellar disc, so that its dominant growth rate exceeds that of the stellar disc. Figure~\ref{fig:GR_ang_m_2_rot} shows how the growth rate depends on the mass fractions of the gas disc, stellar disc and dark halo.
The growth rate varies smoothly with the mass fractions. When the disc is the more massive component, the dominant growth rate varies monotonically with the stellar mass fraction. Increasing the dark-halo mass fraction reduces the self-gravitating contribution and therefore stabilises the disc. In our toy model, $\det [\mathbf{I}-\mathbf{M}(\omega)]=1+\mathcal{O}(f_{\rd})$, so the equation $\det [\mathbf{I}-\mathbf{M}(\omega)]=0$ has no solution when the halo is sufficiently dominant. In particular, the disc studied here is \sugg{stable to all the azimuthal numbers computed ($0\le m\le 5$)} for $f_{\rd}<0.4$\sugg{; since the dominant $m$ increases as $f_{\rd}$ decreases (Appendix~\ref{app:figures}), modes with $m\ge 6$ may still grow below this threshold}.
Conversely, increasing the gas mass fraction while keeping the total disc mass fixed appears to destabilise the disc, because the hydrodynamical component has a \sugg{lower effective velocity dispersion} (see Appendix~\ref{app:def_epsilon}).
Equivalently, converting gas into stars tends to stabilise the disc. \sugg{Over most of the explored parameter space, the fastest-growing mode is not $m=2$: it is axisymmetric ($m=0$) for $f_{\rd}\gtrsim0.5$ and has $m=3$--$5$ at lower disc fractions (Figure~\ref{fig:max_GR_m} and Appendix~\ref{app:figures}). We nevertheless focus on $m=2$, the mode associated with two-armed spirals.}

Figure~\ref{fig:mode_shape_m_2_rot} shows the $m=2$ modes for $(f_{\star}^{\rd},f_{\rd})=(0.5,1.0)$ and $(f_{\star}^{\rd},f_{\rd})=(0.5,0.65)$. The density perturbations (top and middle panels) form a spiral concentrated at the centre of the system. We find no significant dephasing angle $\Delta \phi$ between the gas and stellar modes (see equation~\eqref{eq:delta_phi_app} in Appendix~\ref{app:compute_ratio}\sugg{ and Figure~\ref{fig:ang_m_2_rot}}).
This is expected,  because all components share the scale length $a$, the two discs have proportional surface densities, nearly identical rotation and are
both dynamically cold, so they respond to the common potential perturbation in almost the same way, and the coupled mode is essentially a single-disc mode
shared by both components. The residual offset reflects the small differences between the two responses, acting through the growth of the mode: $\Delta\phi$
is nearly proportional to $\mathrm{Im}(\omega)$ in the cases shown. Larger offsets require components with different radial profiles, temperatures or
rotation, or the dissipative, nonlinear response of the gas \citep{Roberts1969} that produces the offsets between stellar arms and dust
lanes in observed spirals, which is beyond the present analysis.
Increasing the relative mass of the dark halo tends to unwind the spiral. The bottom panels show the DF response in $(R,v_R)$ space along the $\phi=0$ direction (i.e., the positive $x$ direction). We observe an alternation of positive (in red) and negative (in blue) contributions.

Figure~\ref{fig:dSigma_vR_m_2_rot} shows the mean radial velocity response of the stellar component along $\phi=0$, alongside the density response. The stellar velocities are distributed asymmetrically: the inner side of an overdensity (or underdensity) gains (or loses) outward-moving orbits, while its outer side gains (or loses) inward-moving orbits. Thus, stars move from underdense regions towards overdense regions, that is, towards the spiral arms.

Another quantity of interest is the full width at half-maximum (FWHM) of the $m=2$ modes.
Figure~\ref{fig:mode_armwidth_m_2_all} shows the stellar-mode FWHM and corresponding to the map in Figure~\ref{fig:GR_ang_m_2_rot}. The two components have similar FWHMs -- with a relative difference of $\sim 2\%$ that increases to $\sim 10\%$ in the stellar-only disc limit  -- although the gas mode is slightly broader. An increase in FWHM coincides with disc stabilisation. In particular, converting gas into stars increases the FWHM of the $m=2$ instability.

\section{Conclusions and perspectives}
\label{sec:discussion}

\subsection{Conclusion}
\label{sec:conclusion}
This paper has introduced a straightforward multi-component extension of the Kalnajs matrix method to compute the global linear response of a coupled galactic system comprising a static dark matter halo, a live razor-thin stellar disc and a live razor-thin gaseous disc. By treating the mutual gravitational coupling between stars and gas globally, the method recovers the tightly wound local WKB dispersion relation in the asymptotic cold-disc limit while capturing the long-range interactions omitted by local treatments.

Applying this coupled matrix method to a parametrised gas-disc/stellar-disc/halo model shows that the relative mass fractions of the galactic components determine the system's global stability \sugg{and mode geometry, while the angular phase shift between the stellar and gaseous spiral arms remains below $1^{\circ}$ for the model considered}.
Our primary findings are the following: 
\begin{itemize}
\item Increasing the dark matter halo mass fraction stabilises the coupled disc system, eventually suppressing all gravitational instabilities \sugg{with $0\le m\le 5$} when the halo potential is sufficiently dominant.
\item Increasing the stellar mass fraction while keeping the total disc mass fixed stabilises the system, provided the dark matter halo is not overwhelmingly dominant.
\item The $m=2$ modes for our model are weakly wound spirals in which the gas and stellar responses are almost in phase. The DF response also indicates that stars tend to \sugg{converge towards the spiral arms}.
\item More stable configurations, for instance those in which gas has been converted into stars, host radially broader $m=2$ modes (larger FWHM).
\item The azimuthal number $m$ of the dominant mode increases as the halo becomes more massive\sugg{, from $m=0$ when the disc dominates the mass to $m=5$ near the stability threshold (among the $0\le m\le 5$ modes computed)}.
\end{itemize}

Quantifying the geometry, amplitude and phase of these coupled modes is a first step towards linking global disc dynamics to the location and strength of gas compression, and hence to observed star-formation laws
 \citep{Leroy2008,Sun2020,Marchuk2025}. 

\subsection{Perspectives}
\label{sec:perspectives}
The multi-component matrix method presented in this work relies on simplifying structural assumptions that define clear avenues for future theoretical development.

The current model uses \sugg{Kuzmin--Toomre} surface-density profiles for analytical convenience; these are a crude representation of a real galaxy.
Extending the response-matrix formalism to exponential discs embedded in an NFW dark halo\sugg{ \citep{Navarro1997}}, with a stellar bulge and distinct scale lengths, would provide a more realistic representation of galactic mass distributions and could enable tighter constraints on local star-formation efficiencies.
Varying the steepness of the rotation curve would probe the potentially strongly baryon-dominated, high-redshift galactic discs \sugg{suggested by the falling outer rotation curves of massive star-forming galaxies at $z\sim1$--$2$ \citep{Genzel2017,Nelson2024}}.
 
The razor-thin approximation for the gaseous and stellar components overestimates local self-gravity at short wavelengths \citetext{\citealp{Fouvry17}\sugg{; \citealp{Romeo1992,Romeo2013}}}. Future iterations should incorporate finite vertical thickness \citep{Tep2025}, which \sugg{is expected to stabilise} the system and alters the geometry, growth rates and angular dephasing of the coupled modes.
 
It would be useful to vary the mass of a bulge component, since central mass concentration, which steepens the inner rotation curve, is a critical parameter for gas-rich galaxies. In cosmological simulations, it determines when galaxies settle into discs and stop forming stars in bursts \citep{Hopkins2023}. In idealised simulations of high-redshift discs, the degree of baryon dominance determines whether star-forming bars and bulges form \citep{Bland-Hawthorn2024,villaalatorre2026}.

It would also be worthwhile to replace the static dark matter potential with a dynamically responsive (live) halo \citep{Weinberg1998}. A live halo participates in the modal response by exchanging angular momentum with the baryonic discs at resonances, thereby modifying the growth rates of global instabilities.

Finally, the linear-response formalism presented here could be extended to time-response theory. Building on previous work \citep{Zang1976,Toomre1981,Weinberg1998,Dootson2022,Rozier2022,Rozier2024}, this approach would compute directly the time evolution of a disc's response to external (e.g. a satellite fly-by) or internal (e.g. a supernova explosion) perturbations to the potential, rather than computing its growing and damped modes. This theory would have many applications. Theoretically, it could be used to study the effects of short- or long-lived potential perturbations on \sugg{the responsiveness of stable galactic discs}. Observationally, past \citep{GAIADR3} and future Gaia data releases will provide a wealth of information on the kinematics of the Milky Way, its streams and its satellites. Applying time-response theory to the Milky Way potential under these perturbations could probe the structure of its dark-halo potential and the shape of its stellar DF.

\section*{Data availability}

The data underlying this article are available from the authors on reasonable request.
The code \texttt{LinearResponseDisk}, written in {\tt Julia}~\citep{JuliaCite}\sugg{,}
is available at the URL: \href{https://github.com/KerwannTEP/LinearResponseDisk}{https://github.com/KerwannTEP/LinearResponseDisk}.

\section*{Acknowledgements}

This work is partially supported by the grants ExaSKAle ANR-24-CE31-5182, 
GALBAR ANR-25-CE31-4684 and BEYOND-BL ANR-25-CE57-2626 of the French Agence Nationale de la Recherche. 
This project has received financial support from the CNRS through the MITI interdisciplinary programs.
 Artificial intelligence was  used sparingly  to refine the phrasing.
This work has made use of the Infinity Cluster hosted by Institut d'Astrophysique de Paris, partially funded by IDF-DIM-ORIGINES-2023-4-11. 
We thank St\'ephane Rouberol for the smooth running of the
Infinity \sugg{Cluster}.

\begin{appendix}

\section{Response matrices}
\label{app:response_matrices}

\subsection{The gas component}
\label{app:matrix_gas}

Following \citet{Aoki1979}, the evolution of a gas disc coupled gravitationally to a stellar disc and a dark halo is governed by the continuity and Euler equations:
\begin{subequations}
\label{eq:gas_continuity_euler_app}
\begin{align}
&\frac{\p \Sigma}{\p t} + \bnab \cdot (\Sigma \bv) = 0, \\
& \frac{\p \bv}{\p t} + (\bv \cdot \bnab) \bv = -\frac{\bnab P}{\Sigma} - \bnab \psi.
\end{align}
\end{subequations}
Using polar coordinates $(R,\phi)$, we can expand these equations
\begin{subequations}
\begin{align}
&\frac{\p \Sigma}{\p t} + \frac{1}{R}\frac{\p}{\p R}\big[R \Sigma v_R\big] + \frac{1}{R}\frac{\p}{\p \phi}\big[\Sigma v_{\phi}\big]= 0, \\
& \frac{\p v_R}{\p t} +v_R \frac{\p v_R}{\p R} + \frac{v_{\phi}}{R} \frac{\p v_R}{\p \phi} - \frac{v_{\phi}^2}{R} = -\frac{1}{\Sigma} \frac{\p P}{\p R}- \frac{\p \psi}{\p R},\\
& \frac{\p v_{\phi}}{\p t} +v_R \frac{\p v_{\phi}}{\p R} + \frac{v_{\phi}}{R} \frac{\p v_{\phi}}{\p \phi}  + \frac{v_R v_{\phi}}{R}= -\frac{1}{R \Sigma} \frac{\p P}{\p \phi}-\frac{1}{R} \frac{\p \psi}{\p \phi}.
\end{align}
\end{subequations}
We linearise these equations by letting $\Sigma = \Sigma_{\rg} + \delta \Sigma$, $\psi = \psi_0 + \delta \psi$, $v_R = 0 + \delta v_R$, $v_{\phi} = R \Omega_{\rg}(R) + \delta v_{\phi}$, and $P = P_{\rg} + \delta P$, with
\begin{align}
\Omega_{\rg}^2=\frac{1}{R}\bigg[\frac{\rd \psi_0}{\rd R} + \frac{1}{\Sigma_{\rg}}\frac{\rd P_{\rg}}{\rd R}\bigg].
\end{align}
Here, $\Sigma_{\rg}$ is the equilibrium density and $\psi_0$ is the total equilibrium potential of the gas, stars and dark halo. The perturbation $\delta \Sigma$ is the gas surface-density perturbation, while $\delta \psi$ is the combined potential perturbation from the gas and stellar discs.
 We assume that the gas is a polytrope, that is, $P=\gamma \Sigma^{\Gamma}$.  It follows that
\begin{subequations}
\begin{align}
&\frac{\p \delta\Sigma}{\p t} + \frac{1}{R}\frac{\p}{\p R}\big[R \Sigma_{\rg} \delta v_R\big] + \frac{\Sigma_{\rg}}{R}\frac{\p}{\p \phi}\big[ \delta v_{\phi}\big]+\Omega_{\rg} \frac{\p}{\p \phi}\big[\delta \Sigma\big]= 0, \\
& \frac{\p \delta  v_R}{\p t} + \Omega_{\rg} \frac{\p \delta v_R}{\p \phi} -2 \Omega_{\rg} \delta v_{\phi}  = -\frac{\p W}{\p R},\\
& \frac{\p \delta v_{\phi}}{\p t} + \frac{\kappa_{\rg}^2}{2\Omega_{\rg}} \delta v_R + \Omega_{\rg} \frac{\p \delta v_{\phi}}{\p \phi}   = -\frac{1}{R}\frac{\p W}{\p \phi},
\end{align}
\end{subequations}
where $W=\gamma \Gamma \Sigma_{\rg}^{\Gamma-2} (\delta \Sigma) + \delta \psi$ and $\kappa_{\rg}$ is the epicyclic frequency defined by
\begin{align}
\kappa_{\rg}^2 &= \frac{1}{R^3} \frac{\rd}{\rd R} (R^4 \Omega_{\rg}^2)  = 2 \Omega_{\rg} \bigg(2 \Omega_{\rg} + R \frac{\rd \Omega_{\rg}}{\rd R} \bigg).
\end{align}
We define the Fourier transform \sugg{with respect to} $\phi$ using its $2\pi$ periodicity as
\begin{subequations}
\begin{align}
X(R,\phi,t) &= \sum_m X_m(R,t) \,e^{i m \phi} ,\\
X_m(R,t) &= \int_0^{2\pi}\hspace{-1mm} \frac{\rd \phi}{2\pi} X(R,\phi,t)\,e^{-i m \phi}.
\end{align}
\end{subequations}
We also define the Fourier transform in time such that
\begin{subequations}
\begin{align}
\widehat{X}(R,\omega) &= \int_{-\infty}^{\infty} \rd t \, X(R,t)\,e^{i \omega t} ,\\
X(R,t) &= \frac{1}{2\pi} \int_{-\infty}^{\infty} \rd \omega \,\widehat{X}(R,\omega)\,e^{-i \omega t}.
\end{align}
\end{subequations}
We apply the angular Fourier transform to the above equation. Then, we either look for solutions of the form $e^{-i \omega t}$ (resp. we take the temporal Fourier transform) if we look for the modes (resp. the response) of the system. As the two methods involve the same calculations, we will now consider the case of a temporal Fourier transform.\footnote{\label{note:modes}The search for modes of the form $e^{-i \omega t}$ yields relations that are valid for all complex $\omega$, whereas the Fourier transform used to probe the system's response is only valid for $\mathrm{Im}(\omega)>0$. As a consequence, although the Fourier transform method also yields the unstable modes in the $\mathrm{Im}(\omega)>0$ region, its analytic continuation \citep[see, e.g.,][]{Weinberg1994,Fouvry2022} to the $\mathrm{Im}(\omega)<0$ region differs from the modes' equation \citep[see, e.g.,][for further discussion]{BinneyTremaine2008,Olivetti2011,Barre2011,Barre2015}.} 
The above equations then become
\begin{subequations}
\begin{align}
&(-i \omega+ i m \Omega_{\rg})\, \delta\widehat{\Sigma}_m + \frac{1}{R}\frac{\rd}{\rd R}\big[R \Sigma_{\rg} \delta \widehat{v}_{R,m}\big] + \frac{\Sigma_{\rg} (i m)}{R} \delta \widehat{v}_{\phi,m}  = 0, \!\!\\
& (-i \omega + i m \Omega_{\rg}) \, \delta  \widehat{v}_{R,m}  -2 \Omega_{\rg} \delta \widehat{v}_{\phi,m}  = -\frac{\rd \widehat{W}_m}{\rd R},\\
& (-i \omega+ i m \Omega_{\rg})\, \delta \widehat{v}_{\phi,m}  + \frac{\kappa_{\rg}^2}{2\Omega_{\rg}} \delta \widehat{v}_{R,m}  = -\frac{(im)}{R}  \widehat{W}_m.
\end{align}
\end{subequations}
where all perturbed fields are functions of $R$ and $\omega$. We let $\widetilde{\omega}_{\rg}=\omega-m \Omega_{\rg}$ and $\Delta_{\rg} = {\widetilde{\omega}_{\rg}}^2-\kappa_{\rg}^2$. 
Then we can solve the velocity equations
\begin{subequations}
\begin{align}
\delta  \widehat{v}_{R,m} &= \frac{1}{\Delta_{\rg}} \bigg[-i \widetilde{\omega}_{\rg} \frac{\rd \widehat{W}_m }{\rd R} + \frac{2 (im) \Omega_{\rg} }{R} \widehat{W}_m \bigg],\\
 \delta \widehat{v}_{\phi,m}  &= \frac{1}{\Delta_{\rg}} \bigg[-\frac{\kappa_{\rg}^2}{2 \Omega_{\rg}}\frac{\rd \widehat{W}_m }{\rd R} + \frac{m \widetilde{\omega}_{\rg}}{R}\widehat{W}_m \bigg].
\end{align}
\end{subequations}
\sugg{Substituting these expressions into the continuity equation and using $\rd \widetilde{\omega}_{\rg} /\rd R = - m\, \rd\Omega_{\rg} /\rd R$, we obtain}
\begin{align}
 \delta\widehat{\Sigma}_m (R,\omega)&= - \frac{\Sigma_{\rg}}{\Delta_{\rg}} \frac{\rd^2 \widehat{W}_m }{\rd R^2}- \frac{1}{R} \frac{\rd}{\rd R}\bigg[\frac{R \Sigma_{\rg}}{\Delta_{\rg}}\bigg] \frac{\rd \widehat{W}_m }{\rd R} \\
 &+ \bigg(\frac{m^2 \Sigma_{\rg}}{R^2 \Delta_{\rg}} + \frac{2 m }{R \widetilde{\omega}_{\rg}} \frac{\rd}{\rd R} \bigg[\frac{\Sigma_{\rg} \Omega_{\rg}}{\Delta_{\rg}}\bigg] \bigg)\widehat{W}_m 
 =\mathcal{L}_{\rm g}[\widehat{W}_m](R,\omega).\notag
\end{align}
We now consider the bi-orthogonal basis
\begin{subequations}
\begin{align}
\Sigma_n^m(R,\phi) &= \mathcal{D}_n^{m}(R) \,e^{i m \phi},\\
\psi_n^m(R,\phi) &= \mathcal{U}_n^{m}(R) \,e^{i m \phi},
\end{align}
\end{subequations}
and we decompose the gas components as
\begin{subequations}
\begin{align}
\delta \Sigma(R,\phi,t) &= \sum_{n \ell} a_{n\ell}^{\rm g}(t)\Sigma_n^{\ell}(R,\phi)
= \sum_{n \ell} a_{n\ell}^{\rm g}(t)\mathcal{D}_n^{\ell}(R) \,e^{i \ell \phi},\\
\suggm{\delta \psi_{\rm g}}(R,\phi,t) &= \sum_{n \ell} a_{n\ell}^{\rm g}(t)\psi_n^{\ell}(R,\phi)
= \sum_{n \ell} a_{n\ell}^{\rm g}(t)\mathcal{U}_n^{\ell}(R) \,e^{i \ell \phi}.
\end{align}
\end{subequations}
In practice, we will use the bi-orthogonal basis derived by \citet{CluttonBrock1972}. 
It is straightforward to show that
\begin{subequations}
\begin{align}
\delta \widehat{\Sigma}_m(R,\omega) & = \sum_{n} \widehat{a}_{n}^{\rm g}(\omega)\,\mathcal{D}_n^{m}(R) ,\\
\suggm{\delta \widehat{\psi}_{{\rm g},m}}(R,\omega) & = \sum_{n} \widehat{a}_{n}^{\rm g}(\omega)\,\mathcal{U}_n^{m}(R).
\end{align}
\end{subequations}
where we dropped the $\ell=m$ subscript for the coefficients. We immediately obtain the same relation for the stellar component for another set of coefficients $ \widehat{a}_{n}^{\star}(\omega)$. \sugg{The total potential perturbation is $\delta\widehat{\psi}_m=\delta\widehat{\psi}_{{\rm g},m}+\delta\widehat{\psi}_{\star,m}$.}
If we define
\begin{subequations}
\label{eq:P_L_stars}
\begin{align}
\mathrm{P}^{\rm g}_{pq}[\omega] & = -2\pi \int_0^{\infty} \hspace{-3mm}\rd R\,R\  \mathcal{L}_{\rm g}[\gamma \Gamma \Sigma_{\rg}^{\Gamma-2} \mathcal{D}_q^{m}](R,\omega)\, \mathcal{U}_p^{m}(R)^{*},\\
\mathrm{L}^{\rm g}_{pq}[\omega] & = -2\pi \int_0^{\infty} \hspace{-3mm}\rd R\,R\  \mathcal{L}_{\rm g}[\mathcal{U}_q^{m}](R,\omega)\, \mathcal{U}_p^{m}(R)^{*},
\end{align}
\end{subequations}
we obtain the relation
\begin{align}
 \widehat{a}_p^{\rm g} &=\sum_q (\mathrm{P}^{\rm g}_{pq}+\mathrm{L}^{\rm g}_{pq}) \widehat{a}_{q}^{\rm g} +\sum_q \mathrm{L}^{\rm g}_{pq} \widehat{a}_{q}^{\star}.
\end{align}
which corresponds to the matrix equation
\begin{align}
  \widehat{\mathbf{a}}_{\rm g} &=\mathbf{M}_{\rm g} \cdot \widehat{\mathbf{a}}_{\rm g} +\mathbf{L}_{\rm g}\cdot   \widehat{\mathbf{a}}_{\star},
\end{align}
where $\widehat{\mathbf{a}}_{\rm g}=(\widehat{a}_p^{\rm g})_p=(\widehat{a}_{pm}^{\rm g})_p$,  $\widehat{\mathbf{a}}_{\star}=(\widehat{a}_p^{\star})_p=(\widehat{a}_{pm}^{\star})_p$, $\mathbf{P}_{\rm g}=(\mathrm{P}^{\rm g}_{pq})_{pq}$ and $\mathbf{L}_{\rm g}=(\mathrm{L}^{\rm g}_{pq})_{pq}$ for a given $m \in \mathbb{Z}$, while $\mathbf{M}_{\rm g}=\mathbf{P}_{\rm g}+\mathbf{L}_{\rm g}$.

In practice, we compute equations~\eqref{eq:P_L_stars} by using a \sugg{Gauss--Legendre} quadrature \citep{Bogaert2014} with 100 nodes, after compactifying the radial integration interval $[0,\infty)$ on the interval $[-1,1]$ through the change of variables
\begin{align}
R = a \sqrt{\frac{1+\xi}{1-\xi}},
\end{align}
where $a$ is a length scale, which we set to \sugg{the common scale length of the model ($r_{\rm b}=a$, Table~\ref{table:parameters})}.

\subsection{The stellar component}
\label{app:matrix_stars}

The evolution of a stellar disc is described by the \sugg{collisionless} Boltzmann equation:
\begin{align}
\label{eq:boltzmann_eq_app}
\frac{\p F}{\p t} + [F, H] = 0.
\end{align}
We linearise this equation by letting $F=F_0 + \delta F$ and $H = H_0 + \delta \psi$, where $\delta \psi$ contains the total response from the stars (self-response) and the gas (external response). This yields
\begin{align}
\frac{\p \delta F}{\p t} + \bOmega\cdot \frac{\p \delta F}{\p \btheta} - \frac{\p F_0}{\p \bJ}\cdot \frac{\p \delta \psi}{\p \btheta} = 0,
\end{align}
where $\bOmega(\bJ) = \p H_0/\p \bJ$ are the orbital frequencies of the system (not to be confused with the $\Omega_{\rm g}$ of the previous section). 
We consider the Fourier transform on the angle coordinates (not the same as in the previous section) by setting
\begin{subequations}
\begin{align}
X(\bJ,\btheta,t) &= \sum_{\bk} X_{\bk}(\bJ,t) \,e^{i \bk \cdot \btheta},\\
X_{\bk}(\bJ,t) &= \int \frac{\rd \btheta}{(2\pi)^2} X(\bJ,\btheta,t)\,e^{-i \bk \cdot \btheta},
\end{align}
\end{subequations}
whereas we use the same temporal Fourier transform. As in the previous section, we perform the calculations using the Fourier transform method. 
It follows that
\begin{align}
\label{eq:dFk}
 \delta \widehat{F}_{\bk} =-\frac{ \bk \cdot \p F_0/\p \bJ}{ \omega- \bk \cdot \bOmega} \, \delta \widehat{\psi}_{\bk} .
\end{align}
Dropping the $m$ index and using the basis expansion of the perturbations, we can rewrite the above  in the form
\begin{align}
\widehat{a}_{p}^{\star}(\omega)
&=\sum_{q} \mathrm{M}^{\star}_{pq}[\omega] (\widehat{a}_{q}^{\rm g}+\widehat{a}_{q}^{\star}). \label{eq:selfconsistency}
\end{align}
In particular, the components of the stellar response matrix $\mathbf{M}_{\star}=(\mathrm{M}^{\star}_{pq})_{pq}$ read
\begin{align}
\mathrm{M}^{\star}_{pq}&\!=\!(2\pi)^2  \hspace{-1mm}\sum_{k_1k_2} \delta_{m}^{k_2} \hspace{-1mm}\int_0^{\infty} \hspace{-3.5mm} \rd J_R \!\hspace{-1mm}\int_{-\infty}^{\infty} \hspace{-3.5mm}\rd L_z  \frac{\mathbf{k}\! \cdot\! \p F_0/\p \mathbf{J}}{\omega-\mathbf{k}\cdot \boldsymbol{\Omega}} \,W_{pm}^{k_1k_2}(\mathbf{J}) W_{qm}^{k_1k_2}(\mathbf{J}),\!\!
\end{align}
where
\begin{align}
W_{pm}^{k_1k_2}(J_R,L_z) &\!=\! \!\int_{-1}^{1} \hspace{-1mm}\frac{\rd w}{\pi}\, \frac{\rd \theta_1}{\rd w} \,U_p^{m}(R) \,\cos \big(k_1 \theta_1 \!+\! k_2 (\theta_2-\phi) \big).
\end{align}
We refer to \citet{Tremaine1984} and \citet{Petersen2024} for the precise definition of the involved quantities. 
Equation~\eqref{eq:selfconsistency} now corresponds to the matrix equation
\begin{align}
\label{eq:H_star_app}
  \widehat{\mathbf{a}}_{\star} &=\mathbf{M}_{\star}  \cdot \widehat{\mathbf{a}}_{\rm g} +\mathbf{M}_{\star}  \cdot \widehat{\mathbf{a}}_{\star}. 
\end{align}

\subsection{Perturbation of the stellar DF}
\label{app:star_DF_response}

Starting from equation~\eqref{eq:dFk}, we can compute the DF perturbation as follows: 
\begin{align}
\label{eq:dF_mode}
 \delta \widehat{F}(\bJ, \btheta)
 &=\!\sum_{\bk}  \delta \widehat{F}_{\bk}\, e^{i \bk \cdot \btheta}
  \!=\!-\!\sum_{\bk} \frac{ \bk \cdot \p F_0/\p \bJ}{ \omega- \bk \cdot \bOmega} \, \delta \widehat{\psi}_{\bk} \,e^{i \bk \cdot \btheta} \notag\\
  &=  -\!\sum_p (\widehat{a}_{p}^{\rm g}+\widehat{a}_{p}^{\star})\sum_{\bk}  \frac{ \bk \cdot \p F_0/\p \bJ}{ \omega- \bk \cdot \bOmega} \,  \psi_{\bk}^{(p)}(\bJ)\,e^{i \bk \cdot \btheta}.
\end{align}
In particular, the perturbation induced by the dominant mode of azimuthal number $m$ reads
\begin{align}
\label{eq:dF_mode_m}
 \delta \widehat{F}_m(\bJ, \btheta)
 &=  -\!\sum_p (\widehat{a}_{pm}^{\rm g}+\widehat{a}_{pm}^{\star})\sum_{\bk}  \frac{ \bk \cdot \p F_0/\p \bJ}{ \omega- \bk \cdot \bOmega} \,  \psi_{\bk}^{p,m} \,e^{i \bk \cdot \btheta} \\
  &=  -\!\sum_p (\widehat{a}_{pm}^{\rm g}+\widehat{a}_{pm}^{\star})\sum_{\bk}  \frac{ \bk \cdot \p F_0/\p \bJ}{ \omega- \bk \cdot \bOmega} \, W_{pm}^{k_1k_2}(\mathbf{J})\, \delta_{k_2}^m \,e^{i \bk \cdot \btheta} \notag \\
   &=  -\!\sum_p (\widehat{a}_{pm}^{\rm g}+\widehat{a}_{pm}^{\star})\sum_{k_1} \sum_{k_2 =  m} \frac{ \bk \cdot \p F_0/\p \bJ}{ \omega- \bk \cdot \bOmega} \, W_{pm}^{k_1k_2}(\mathbf{J}) \,e^{i \bk \cdot \btheta} \notag.
\end{align}
Numerical testing verified that integrating equation~\eqref{eq:dF_mode_m} over velocities does recover the stellar density perturbation
\begin{align}
\delta \Sigma_m^{\star}(R,\phi) &
= \sum_{p} \widehat{a}_{pm}^{\star}\,\mathcal{D}_p^{m}(R) \,e^{i m \phi}.
\end{align}
We can then project the DF perturbation onto \sugg{the $(R,v_R)$ plane} at $\phi=\phi_0$ \begin{align}
\label{eq:dF_mode_RvR} \delta \widehat{F}_m(R,v_R,\phi_0) 
&= R\hspace{-1mm} \int_{-\sqrt{-2\psi[R]-v_R^2}}^{\sqrt{-2\psi[R]-v_R^2}} \rd v_{\phi}  \,\delta \widehat{F}_m(\bJ, \btheta),
\end{align}
where $(\btheta,\bJ)$ are the \sugg{angle--action} coordinates corresponding to the phase space coordinates $(R,\phi_0,v_R,v_{\phi})$. 

\subsection{Overlap between the gas and stellar modes}
\label{app:compute_ratio}

We wish to obtain the relation given in equations~\eqref{eq:ratio_gas_stars} and \eqref{eq:rad_ang_overlap}. As that relation is trivial for $m=0$, we will now consider the case $m\neq 0$. First, we write the modes in the form
\begin{align}
 \Sigma_{\rm gas} =  \frac{ \Sigma_{\mathrm{gas}, \mathrm{c} } + \Sigma_{\mathrm{gas}, \mathrm{c} }^{*} }{2} \quad;\quad \Sigma_{\rm stars} =  \frac{ \Sigma_{\mathrm{stars}, \mathrm{c} } + \Sigma_{\mathrm{stars}, \mathrm{c} }^{*} }{2},
 \end{align}
where we introduced the complex eigenmodes
\begin{subequations}
 \begin{align}
\Sigma_{\mathrm{gas}, \mathrm{c}} (R,\phi) &=   \sum_{n} \widehat{a}_{n}^{\rm g} \,\mathcal{D}_n^m(R)\, e^{i m \phi}  ,\\
 \Sigma_{\mathrm{stars}, \mathrm{c} }(R,\phi) &=  \sum_{n} \widehat{a}_{n}^{\star} \,\mathcal{D}_n^m(R)\, e^{i m \phi} .
 \end{align}
 \end{subequations}
\sugg{We define the inner product $\langle \Sigma_1,\Sigma_2\rangle=-\int \rd \br\, \Sigma_1\, \psi[\Sigma_2]^{*}$, where $\psi[\Sigma]$ is the potential generated by $\Sigma$, and $\widehat{\mathbf{a}}_{\rm g}\cdot\widehat{\mathbf{a}}_{\star}=\sum_n \widehat{a}_n^{\rm g}\,(\widehat{a}_n^{\star})^{*}$.} Using biorthogonality, it follows that
\begin{align}
 \langle  \Sigma_{\rm gas},   \Sigma_{\rm stars}\rangle 
  &\!=\!\frac{1}{4} \bigg[\langle \Sigma_{\mathrm{gas}, \mathrm{c}},    \Sigma_{\mathrm{stars}, \mathrm{c}}\rangle\!+\!\langle \Sigma_{\mathrm{gas}, \mathrm{c}}^{*},    \Sigma_{\mathrm{stars}, \mathrm{c}}^{*}\rangle \bigg]\notag\\
    &\!=\! \frac{\widehat{\mathbf{a}}_{\rm g} \cdot\ \hspace{-1mm} \widehat{\mathbf{a}}_{\star}+(\widehat{\mathbf{a}}_{\rm g} \cdot\ \hspace{-1mm} \widehat{\mathbf{a}}_{\star})^{*}}{4}
    \!=\! \frac{1}{2} \mathrm{Re}\left[\widehat{\mathbf{a}}_{\rm g} \cdot\ \hspace{-1mm} \widehat{\mathbf{a}}_{\star}\right].
 \end{align}
Similarly, we can show that
\begin{subequations}
 \begin{align}
||  \Sigma_{\rm gas}||^2
  &\!=\!\frac{1}{4} \bigg[\langle \Sigma_{\mathrm{gas}, \mathrm{c}},    \Sigma_{\mathrm{gas}, \mathrm{c}}\rangle\!+\!\langle \Sigma_{\mathrm{gas}, \mathrm{c}}^{*},    \Sigma_{\mathrm{gas}, \mathrm{c}}^{*}\rangle \bigg] \!=\! \frac{||\widehat{\mathbf{a}}_{\rm g} ||^2}{2},\\
  ||  \Sigma_{\rm stars}||^2
  &\!=\!\frac{1}{4} \bigg[\langle \Sigma_{\mathrm{stars}, \mathrm{c}},    \Sigma_{\mathrm{stars}, \mathrm{c}}\rangle\!+\!\langle \Sigma_{\mathrm{stars}, \mathrm{c}}^{*},    \Sigma_{\mathrm{stars}, \mathrm{c}}^{*}\rangle \bigg] \!=\! \frac{||\widehat{\mathbf{a}}_{\star} ||^2}{2},
 \end{align}
 \end{subequations}
\begin{figure}
\centering
\includegraphics[width=0.99 \columnwidth]{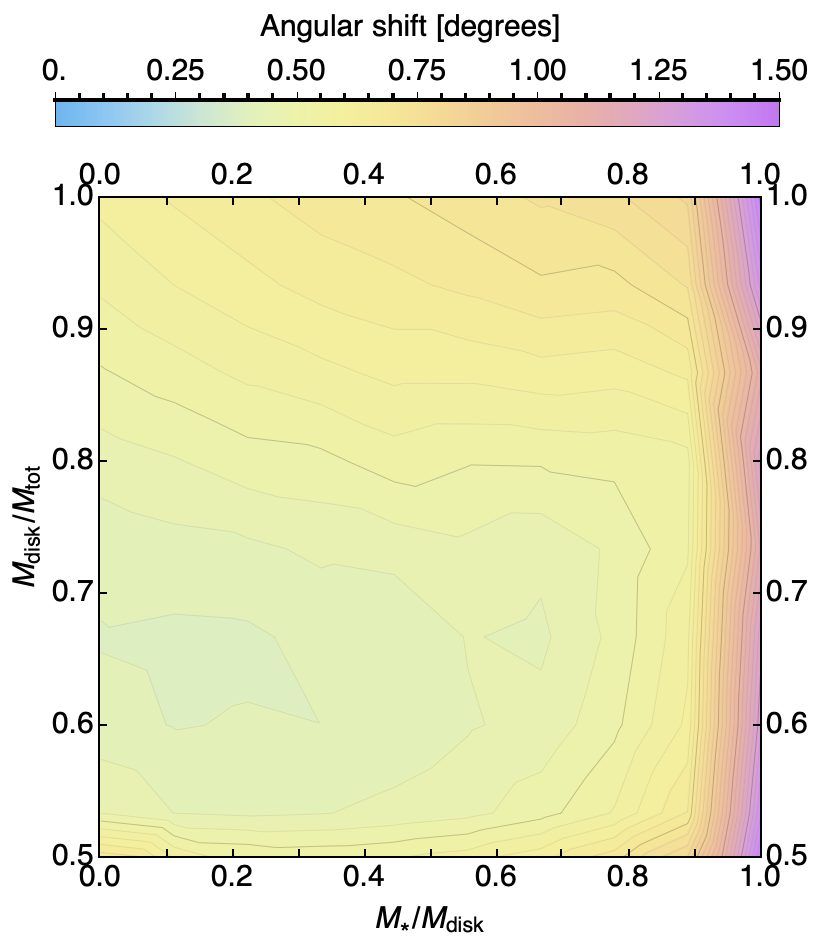}
\caption{ Sampling of the dephasing angle $\Delta \phi$, defined in equation~\eqref{eq:delta_phi_app}, \sugg{for} the same system as in Figure~\ref{fig:GR_ang_m_2_rot}. 
}
\label{fig:ang_m_2_rot}
\end{figure}
Finally, we obtain
\begin{align}
 \mathfrak{O}=\frac{\langle  \Sigma_{\rm gas},   \Sigma_{\rm stars}\rangle }{|| \Sigma_{\rm gas}||\, || \Sigma_{\rm stars}||}
\!=\! \frac{ \mathrm{Re}\left[\widehat{\mathbf{a}}_{\rm g} \cdot\ \hspace{-1mm} \widehat{\mathbf{a}}_{\star}\right]/2}{\big(||\widehat{\mathbf{a}}_{\rm g} ||/\hspace{-1mm}\sqrt{2}\big)\big(||\widehat{\mathbf{a}}_{\star} ||/\hspace{-1mm}\sqrt{2}\big)}
 \!=\! \frac{ \mathrm{Re}\left[\widehat{\mathbf{a}}_{\rm g} \cdot\ \hspace{-1mm} \widehat{\mathbf{a}}_{\star}\right]}{|| \widehat{\mathbf{a}}_{\rm g} || \, || \widehat{\mathbf{a}}_{\star} ||}.\!
 \end{align}
We can then extract the radial and angular part via the decomposition
\begin{align}
 \label{eq:ratio_gas_stars}
 \mathfrak{O}\eqdef\frac{\langle  \Sigma_{\rm gas},   \Sigma_{\rm stars}\rangle }{|| \Sigma_{\rm gas}||\, || \Sigma_{\rm stars}||}
 = \mathcal{R}\ \mathcal{A},
\end{align}
where  we defined the \textit{radial overlap} ${\mathcal{R} \!\in\! [0,1]}$ and the \textit{angular shift} ${\mathcal{A} \!\in\! [-1,1]}$ for $m\neq 0$\footnote{In the case $m=0$, we replace $\suggm{\widehat{\mathbf{a}}_{\rm g}}$ and $\suggm{\widehat{\mathbf{a}}_{\star}}$ by their real parts.} \begin{align}
 \label{eq:rad_ang_overlap}
\mathcal{R} = \frac{\sum_n |\widehat{a}_{n}^{\rm g} \widehat{a}_{n}^{\star}|}{\suggm{||\widehat{\mathbf{a}}_{\rm g}||\,||\widehat{\mathbf{a}}_{\star}||}}
\quad;\quad
\mathcal{A} = \frac{\sum_n |\widehat{a}_{n}^{\rm g} \widehat{a}_{n}^{\star}| \cos\big(\!\arg \widehat{a}_{n}^{\rm g} - \arg \widehat{a}_{n}^{\star} \big)} {\sum_n |\widehat{a}^{\rm g}_{n} \widehat{a}_{n}^{\star}|}.
 \end{align}
\sugg{These expressions follow by writing each coefficient in terms of its modulus and argument. The bounds on the radial overlap follow from the Cauchy--Schwarz inequality, and those on the angular shift from the triangle inequality.}
We can show from equations~\eqref{eq:modes_gas_stars_shape} that \begin{align}
  \delta \Sigma_{\rm gas} (R,\phi+\Delta \phi )=   \delta \Sigma_{\rm stars} (R,\phi ) \, \Rightarrow \, 
 \begin{cases}
\mathcal{R}\hspace{0.7mm} =1&,\\
\mathcal{A}=\cos (m \,\Delta \phi)&.
\end{cases}
\end{align}
In particular, a complete overlap of the modes yields $ {|\mathcal{A}|\!=\!1}$, while modes in  quadrature  yield ${ \mathcal{A}\!=\!0}$. Therefore, we obtain an estimator for the angular dephasing between the gas and stellar modes for the azimuthal number $m\neq0$:
\begin{align}
\label{eq:delta_phi_app}
\Delta \phi=\frac{\cos^{-1} (\mathcal{A} )}{m} .
\end{align}
As an example, we illustrate this quantity in Figure~\ref{fig:ang_m_2_rot}. For the system studied here, the similar stellar and gas components lead to a very small dephasing angle, below $1^{\circ}$.
\iffalse
\begin{align}
|\mathcal{R}|&=1  \Leftrightarrow \widehat{\mathbf{a}} \propto \widehat{\mathbf{b}},\\
|\mathcal{A}|&=1  \Leftrightarrow \forall n,\, \arg \widehat{a}_{n} - \arg \widehat{b}_{n} \in \{0,\pi\} \quad (\mathrm{mod} \, 2\pi)
\end{align}
\fi

\section{Validation of the response matrices}
\label{app:matrix_validation}

\subsection{The gas response}
\label{app:matrix_validation_gas}

We compare our calculation of the pure-gas modes using our implementation of the gas response matrix with the prediction given by \citet{Aoki1979}, for $n_{\max}=25$ and $\varepsilon_0=0.05$. We obtain the same eigenmodes (see Table~\ref{table:modes_aoki_0.05}) with a maximum difference of 1.7 \%.
\begin{table}[h!]
\tiny
\centering
\setlength{\tabcolsep}{.3em}
 \begin{tabular}{|c|c|c|c|}
\hline
$m$ & Mode &  \citet{Aoki1979}  & This work\\
\hline
\hline
0   & 1   &  $0 + 3.241\, i$ & $ 0 + 3.241\,i $ \\
0   & 2   &  $0 + 3.035\, i$ & $ 0 + 3.035 \,i$  \\
0  & 3   &  $0 + 2.830\, i$ & $ 0 + 2.831\,i$  \\
0  & 4   &  $0 + 2.628\, i$ & $ 0 + 2.628\,i$  \\
0  & 5   &  $0 + 2.427\, i$ & $ 0 + 2.428\,i$  \\
\hline
\hline
1   & 1   &  $0.959 + 3.235\, i$ & $ 0.959 + 3.237 \, i $ \\
1   & 2   &  $0.939 + 3.029\, i$ & $ 0.939 + 3.030\,i $  \\
1  & 3   &  $0.920 + 2.813\, i$ & $ 0.918 + 2.825 \,i $  \\
1  & 4   &  $0.896 + 2.616\, i$ & $ 0.895 + 2.622 \,i $  \\
1  & 5   &  $0.878 + 2.382\, i$ & $ 0.870 + 2.422 \,i$  \\
\hline
\hline
2   & 1   &  $1.913 + 3.223\, i$ & $ 1.913 + 3.224 \,i$ \\
2   & 2   &  $1.873 + 3.014\, i$ & $ 1.873 + 3.015 \,i$  \\
2  & 3   &  $1.829 + 2.805\, i$ & $ 1.830 + 2.808\,i $  \\
2  & 4   &  $1.782 + 2.599\, i$ & $ 1.784 + 2.604\,i $  \\
2 & 5   &  $1.729 + 2.389\, i$ & $ 1.735 + 2.402 \,i $ \\
\hline
\hline
3   & 1   &  $2.857 + 3.202\, i$ & $2.857 + 3.203\, i $ \\
3   & 2   &  $2.796 + 2.990\, i$ & $2.796 + 2.991\,i $  \\
3  & 3   &  $2.730 + 2.781\, i$ & $ 2.731 + 2.781\,i $  \\
3  & 4   &  $2.658 + 2.574\, i$ & $ 2.660 + 2.574\,i $  \\
3 & 5   &  $2.578 + 2.369\, i$ & $ 2.584 + 2.371\,i $ \\
\hline
\hline
4   & 1   &  $3.788 + 3.172\, i$ & $3.788 + 3.172\, i$ \\
4   & 2   &  $3.704 + 2.956\, i$ & $ 3.704 + 2.956\,i $  \\
4  & 3   &  $3.614 + 2.743\, i$ & $ 3.614 + 2.743 \,i $  \\
4  & 4   &  $3.516 + 2.534\, i$ & $ 3.517 + 2.533\,i $  \\
4 & 5   &  $3.410 + 2.329\, i$ & $ 3.412 + 2.327\,i $ \\
\hline
\end{tabular}
\caption{Comparison with the modes obtained by \citet{Aoki1979} (see table~1 therein), for $\varepsilon_0=0.05$ and $n_{\max}=25.$
}
\label{table:modes_aoki_0.05}
\end{table}
We also obtain the same mode shapes.

\subsection{The stellar response}
\label{app:matrix_validation_stars}

Using the same implementation of the stellar response matrix as the \texttt{LinearResponse.jl} package, we recover exactly the dominant $m=2$ modes of the Zang discs reported by \citet{Petersen2024}.

In addition, we recover the \sugg{fully} rotating Miyamoto modes computed by \citet{Pichon1997}  \citep[without the boundary integral resulting from the Lynden-Bell sharp parameterisation of rotation, see][]{LyndenBell1960,Rozier2019} with a precision of 1.4 \% (see Table~\ref{table:modes_miyamoto_pichon}).
\begin{table}[h!]
\tiny
\centering
\setlength{\tabcolsep}{.3em}
 \begin{tabular}{|c|c|c|}
\hline
$m_{\rm M}$ &  \citet{Pichon1997}  & This work\\
\hline
\hline
2   &  $0.598 + 0.204\, i$ &  $ 0.590 + 0.204 \,i $ \\
3   &  $0.714 + 0.294\, i$ &  $ 0.714 + 0.294\,i $  \\
4  &  $0.810 + 0.371\, i$ &  $  0.821 + 0.372\,i $  \\
5  &  $0.916 + 0.445\, i$ &  $ 0.917 + 0.445\,i $  \\
\hline
\end{tabular}
\caption{Comparison with the dominant modes given in \citet{Pichon1997} (see table~4.3 therein), using $n_{\max}=45$.
}
\label{table:modes_miyamoto_pichon}
\end{table}
Furthermore, our calculations agree to within 10\% with those of \citet{Jalali2005} and to within 12\% with those of \citet{Polyachenko2026} (see Table~\ref{table:modes_miyamoto_boundary}), both of which include the boundary term.\footnote{Rather than computing the boundary integral arising from the sharp $\sgn(\Lz)$ distribution of the fully rotating Miyamoto DF, we used the sequence of smooth approximations defined in equation~(35) of \citet{Polyachenko2026} and extrapolated to the sharp limit.}
\begin{table}[h!]
\tiny
\centering
\setlength{\tabcolsep}{.3em}
 \begin{tabular}{|c|c|c|c|}
\hline
$m_{\rm M}$ &  \citet{Jalali2005}  &  \citet{Polyachenko2026}  & This work\\
\hline
\hline
3   &  $1.650 + 0.939\, i$ &$1.830 + 0.817\, i$ &  $ 1.767 + 0.918\,i  $ \\ 
5   &  $1.826 + 1.216\, i$ & Not computed & $ 1.981 + 1.158\,i $  \\
7  &  $1.926 + 1.465\, i$ & Not computed & $  2.111 + 1.376\,i $  \\
\hline
\end{tabular}
\caption{Comparison with the dominant modes given in \citet{Jalali2005}   (see table~1 therein) and \citet{Polyachenko2026} (see table~2 therein), using $n_{\max}=45$.
}
\label{table:modes_miyamoto_boundary}
\end{table}
We also obtain the same mode shapes.

\section{Response of a tightly wound spiral in a cold disc}
\label{app:wkb_limit}

\subsection{The WKB basis}
\label{app:wkb_basis}

The WKB basis elements \citep{Fouvry2015a} are a basis tailored to expand a potential-density pair in the context of the WKB assumptions. 
The potential elements \sugg{read}
\begin{align}
\psi_{k,m}^{R_0}(R,\phi) = \mathcal{A}_{k}^{R_0} e^{i k R} \mathcal{B}_{R_0}(R) \,e^{i m \phi},
\end{align}
where $\mathcal{A}_{k}^{R_0} = \sqrt{G/(R_0 |k| )}$ and
\begin{align}
 \mathcal{B}_{R_0}(R) = \frac{1}{(\pi \sigma^2)^{1/4}} \exp \left[ -\frac{(R-R_0)^2}{2 \sigma^2}\right].
\end{align}
The basis elements are indexed by $(k,R_0,m)$, and $\sigma$ is a fixed parameter.
We can show that the associated density elements are related to the potential elements through the relation
\begin{align}
\label{eq:sigma_psi_wkb}
\Sigma_{k,m}^{R_0}(R,\phi) =- \frac{|k|}{2 \pi G} \psi_{k,m}^{R_0}(R,\phi).
\end{align}
Finally, this basis set is bi-orthogonal if the following requirements are met
\begin{align}
\label{eq:cond_basis_1}
\Delta R_0 \gg \sigma \gg \frac{1}{\Delta k},
\end{align}
where $\Delta R_0 $ is the separation between the indices $R_0$ and $\Delta k$ is \sugg{the}  separation between the indices $k$.

Applying the WKB assumptions to this basis yields the conditions
\begin{align}
\label{eq:cond_basis_wbk}
k R \gg 1\quad \mathrm{and} \quad k \sigma \gg \frac{R_{\rm sys}}{\sigma},
\end{align}
where $R_{\rm sys}$ is the typical size of the system.

\subsection{The gas component}
\label{app:wkb_gas}

Let us consider equations~\eqref{eq:P_L_stars}. In particular, we have that
\begin{align}
\mathcal{L}_{\rm g}\!=\! -\hspace{-0.3mm} \frac{\Sigma_{\rg}}{\Delta_{\rg}}\hspace{-0.3mm} \frac{\rd^2 f }{\rd R^2} \hspace{-0.3mm} \!-\! \hspace{-0.3mm} \frac{1}{R} \frac{\rd}{\rd R}\bigg[\!\frac{R \Sigma_{\rg}}{\Delta_{\rg}}\!\bigg] \frac{\rd f }{\rd R} 
 \hspace{-0.3mm} \!+\!\hspace{-0.3mm}  \bigg(\frac{m^2 \Sigma_{\rg}}{R^2 \Delta_{\rg}}\hspace{-0.3mm}  \!+\!\hspace{-0.3mm}  \frac{2 m }{R \widetilde{\omega}_{\rg}} \frac{\rd}{\rd R} \bigg[\!\frac{\Sigma_{\rg} \Omega_{\rg}}{\Delta_{\rg}}\!\bigg] \bigg)f, \!\!
\end{align}
where $f=\mathcal{U},\mathcal{D}$ is a radial basis element satisfying the WKB assumption $|k R| \gg 1$. Using the slow variation of $\mathcal{B}_{R_0}(R)$ compared with the $e^{i k R}$, we can drop all terms in $\mathcal{L}$ apart from the first one \citep[see, e.g., section 6.2.2.c of][]{BinneyTremaine2008}. It follows that
\begin{align}
\mathcal{L}^{\rm g}[f_{k}^{R_0}]\simeq - \frac{\Sigma_{\rg}}{\Delta_{\rg}} \frac{\rd^2 f_{k}^{R_0} }{\rd R^2} =   \frac{ k^2 \Sigma_{\rg}}{\Delta_{\rg}}f_{k}^{R_0}.
\end{align}
\sugg{Hence,}
\begin{align}
\label{eq:L_stars_WKB}
\mathrm{L}^{\rm g}_{pp}[\omega] & = -2\pi \int_0^{\infty} \hspace{-3mm}\rd R\,R\   \frac{ k_p^2 \Sigma_{\rg}}{\Delta_{\rg}} \mathcal{U}_p^{m}(R)  \, \mathcal{U}_p^{m}(R)^{*},\\
&= -2\pi \int_0^{\infty} \hspace{-3mm}\rd R\,R\  \bigg(- \frac{ 2\pi G |k_p| \Sigma_{\rg}}{\Delta_{\rg}}\bigg) \mathcal{D}_p^{m}(R)  \, \mathcal{U}_p^{m}(R)^{*}.\notag
\end{align}
and
\begin{align}
\label{eq:P_stars_WKB}
\mathrm{P}^{\rm g}_{pp}[\omega] & = -2\pi \int_0^{\infty} \hspace{-3mm}\rd R\,R\   \frac{ k_p^2 c_{\rg}^2 }{\Delta_{\rg}} \mathcal{D}_p^{m}(R)  \, \mathcal{U}_p^{m}(R)^{*},
\end{align}
where ${c_{\rg}^2  \!=\! \gamma \Gamma \Sigma_{\rg}^{\Gamma-1}}$. 
On the other hand, because of equation~\eqref{eq:cond_basis_1}, all the off-diagonal terms vanish (at leading order).
It follows that
\begin{align}
\label{eq:M_stars_WKB}
1-\mathrm{M}_{pp}^{\rm g}& = 
-2\pi \int_0^{\infty} \hspace{-3mm}\rd R\,R\  \bigg( 1\!-\!\frac{k_p^2 c_{\rg}^2}{\Delta_{\rg}} \!+\! \frac{ 2\pi G |k_p| \Sigma_{\rg}}{\Delta_{\rg}}\bigg) \mathcal{D}_p^{m}(R) \mathcal{U}_p^{m}(R)^{*},\notag\\
&=\frac{\mathcal{A}^2 |k|}{G} \int_0^{\infty} \hspace{-3mm}\rd R\,R\  \bigg( 1\!-\!\frac{k_p^2 c_{\rg}^2}{\Delta_{\rg}} \!+\! \frac{ 2\pi G |k_p| \Sigma_{\rg}}{\Delta_{\rg}}\bigg) \mathcal{B}_p^{m}(R)^2,
\end{align}
where we used equation~\eqref{eq:sigma_psi_wkb} and the biorthogonality relation
\begin{align}
\delta_{pq}& = 
-2\pi \int_0^{\infty} \hspace{-3mm}\rd R\,R\, \mathcal{D}_p^{m}(R)  \, \suggm{\mathcal{U}_q^{m}(R)^{*}}.
\end{align}
Now, we can prove that for any bounded function $\varphi(R)$ \sugg{that is continuous at $R_0$,} and any radius $R_0 >0$,
\begin{align}
\lim_{\sigma \rightarrow 0^{+}} \frac{1}{\sqrt{\pi \sigma^2}} \int_{0}^{\infty}\hspace{-3mm} \rd R\, R\, \varphi(R)\,\exp \left[-\frac{(R-R_0)^2}{\sigma^2}\right] = R_0 \varphi(R_0).
\end{align}
Therefore, for $\suggm{\sigma \ll R_0}$, we have that
\begin{subequations}
\begin{align}
\mathrm{L}^{\rm g}_{pp} &\simeq  - \frac{ 2\pi G |k_p| \Sigma_{\rg}}{\Delta_{\rg}},\\
1-\mathrm{M}^{\rm g}_{pp} &\simeq  1-\frac{k_p^2 c_{\rg}^2}{\Delta_{\rg}}+ \frac{ 2\pi G |k_p| \Sigma_{\rg}}{\Delta_{\rg}}.
\end{align}
\end{subequations}

\subsection{The stellar component}
\label{app:wkb_stellar}

Since we want to recover a local dispersion relation, we choose to recompute the response matrix from first principles. Following section 4.8 of \citet{BinneyTremaine2008}, we compute the first velocity moments of the \sugg{collisionless} Boltzmann equation (see equation~\ref{eq:boltzmann_eq}) and obtain a system very similar to equations~\eqref{eq:gas_continuity_euler}.
\begin{subequations}
\label{eq:stellar_continuity_euler}
\begin{align}
&\frac{\p \Sigma}{\p t} + \bnab \cdot (\Sigma \overline{\bv}) = 0, \\
& \frac{\p \overline{\bv}}{\p t} + (\overline{\bv} \cdot \bnab) \overline{\bv} = - \bnab \psi.
\end{align}
\end{subequations}
We recognise the \sugg{analogues} of the continuity and Euler equations for the gas, though the velocity $\bv$ became the mean velocity $\overline{\bv}$ via the relations
\begin{align}
\Sigma  \overline{\bv} = \int \rd \bv \, \bv \, F\quad;\quad
  \Sigma = \int \rd \bv \, F,
\end{align}
and there is no pressure term for a cold stellar disc.
We may then reproduce the derivation from Appendices~\ref{app:matrix_gas} and \ref{app:wkb_gas}, provided we compute $\overline{v}_R$ \citep[see, e.g., section 6.2.2.d of][]{BinneyTremaine2008}. We then obtain the matrix equation
\begin{align}
\label{eq:H_star_wkb}
  \widehat{\mathbf{a}}_{\star} &=\mathbf{L_{\star}}  \cdot \widehat{\mathbf{a}}_{\star} +\mathbf{L_{\star}}\cdot   \widehat{\mathbf{a}}_{\rm g},
\end{align}
where 
\begin{align}
\label{eq:L_stars_wkb}
\mathrm{L}_{pq}^{\star}[\omega] & = -2\pi \int_0^{\infty} \hspace{-3mm}\rd R\,R\  \mathcal{L}_{\star}[\mathcal{U}_p^{m}](R,\omega)\, \mathcal{U}_q^{m}(R)^{*},
\end{align}
with
\begin{align}
\mathcal{L_{\star}}[\delta \psi]&= \frac{ k^2 \Sigma_{\star} \mathcal{F}}{\Delta_{\star}} \delta \psi.
\end{align}
Since the cold stellar disc has no pressure, its angular frequency is
\begin{align}
\Omega_{\star}^2=\frac{1}{R} \frac{\rd \psi_0}{\rd R} \quad;\quad
\kappa_{\star}^2 &= \frac{1}{R^3} \frac{\rd}{\rd R} (R^4 \Omega_{\star}^2).
\end{align}
We therefore defined $\widetilde{\omega}_{\star}=\omega-m \Omega_{\star}$ and $\Delta_{\star} = {\widetilde{\omega}_{\star}}^2-\kappa_{\star}^2$. 
Equations~\eqref{eq:H_star} and \eqref{eq:H_star_wkb} are both valid for all forcings $\widehat{\mathbf{a}}_{\rm g}$ and responses $\widehat{\mathbf{a}}_{\star}$. It follows that 
\begin{align}
(\mathbf{L_{\star}}-\mathbf{M}_{\star} ) \cdot ( \widehat{\mathbf{a}}_{\rm g} + \widehat{\mathbf{a}}_{\star}) = 0,
\end{align}
and therefore $\mathbf{M}_{\star} = \mathbf{L_{\star}}$ in the WKB limit.

Now, following the derivation given in appendix K of \citet{BinneyTremaine2008}, we have that
\begin{align}
\delta F(\bx,\bv,t) = \int_{-\infty}^{t} \hspace{-3mm} \rd t'\, \frac{\p F_0}{\p v_R}(R',v_R',v_{\phi}')\, i k\, \delta \psi(\bx',t'),
\end{align}
where $\delta \psi$ is the potential perturbation, which obeys the WKB assumptions, and
\begin{subequations}
\begin{align}
R'&=R - \frac{ \sigma_R v}{\kappa_{\star} }(\cos \tau-1) + \frac{\sigma_R u}{\kappa_{\star} }\sin \tau,\\
v_R'&=\sigma_R (u \cos \tau + v \sin \tau),\\
v_{\phi}'&=v_{\rm c} + \frac{\sigma_R \suggm{\kappa_{\star}}}{2 \Omega_{\star}}(v \cos \tau - u \sin \tau),\\
\tau &= \kappa_{\star}(t'-t),
\end{align}
\end{subequations}
Its contribution to $\overline{v}_R$ is therefore
\begin{align}
\overline{v}_R =\frac{\int \rd \bv \delta F v_R}{\int \rd \bv F_0}&= \frac{i k \sigma_R^3 \delta \psi  }{2 \Omega_{\star} \Sigma_{\star}}\hspace{-1.5mm} \int_{-\infty}^{\infty} \hspace{-4mm} \rd u u \hspace{-1.5mm} \int_{-\infty}^{\infty} \hspace{-3.5mm} \rd v \hspace{-1mm} \int_{-\infty}^{0} \hspace{-4mm} \rd \tau\, \frac{\p F_0}{\p v_R}(R,\!v_R',\!v_{\phi}') \notag\\
& \times e^{-i \mu v (\cos \tau-1)+i \mu u \sin \tau-i s \tau}= \frac{k\, \widetilde{\omega}_{\star}}{\Delta_{\star}}  \delta \psi\, \mathcal{F},
\end{align}
where $\mu=k \sigma_R/\kappa_{\star}$, $s=\widetilde{\omega}_{\star}/\kappa_{\star}$, and 
\begin{align}
\mathcal{F}&=\frac{i \Delta_{\star}  \sigma_R^3 }{2 \Omega_{\star} \Sigma_{\star} \widetilde{\omega}_{\star}} \hspace{-1mm} \int_{-\infty}^{\infty} \hspace{-4mm} \rd u u \hspace{-1.5mm} \int_{-\infty}^{\infty} \hspace{-3.5mm} \rd v \hspace{-1mm}   \int_{-\infty}^{0} \hspace{-4mm} \rd \tau\, \frac{\p F_0}{\p v_R} e^{-i \mu v (\cos \tau-1)+i \mu u \sin \tau -i s \tau} \\
&=\frac{i  \kappa_{\star} \sigma_R^3 }{2 \Omega_{\star} \Sigma_{\star} }\frac{s^2-1}{s} \hspace{-1mm} \int_{-\infty}^{\infty} \hspace{-4mm} \rd u u \hspace{-1.5mm} \int_{-\infty}^{\infty} \hspace{-3.5mm} \rd v \hspace{-1mm}  \int_{-\infty}^{0} \hspace{-4mm} \rd \tau\, \frac{\p F_0}{\p v_R}  e^{-i \mu v (\cos \tau-1)+i \mu u \sin \tau -i s \tau}\notag\\
&=\frac{i  \kappa_{\star} \sigma_R^3 }{2 \Omega_{\star} \Sigma_{\star} }\frac{s^2-1}{s(1-e^{2\pi i s})} \hspace{-1mm} \int_{-\infty}^{\infty} \hspace{-4mm} \rd u u \hspace{-1.5mm} \int_{-\infty}^{\infty} \hspace{-4mm} \rd v \hspace{-0.8mm}\int_{-2\pi}^{0} \hspace{-4.5mm} \rd \tau \frac{\p F_0}{\p v_R} e^{-i \mu v (\cos \tau-1)+i \mu u \sin \tau -i s \tau}, \notag
\end{align}
where the DF is evaluated at $(R,\!v_R',\!v_{\phi}')$. 
A final change of variables $(\tau,u,v)\leftarrow (\tau+\pi,-u,-v)$ yields
\begin{align}
\label{eq:reduction_factor}
\mathcal{F}\!(R,s,\mu)= \frac{\sigma_R^3 \kappa_{\star}}{4 \Omega_{\star} \Sigma_{\star}} \frac{s^2-1}{ s \sin(\pi s)} \hspace{-0mm}  &\int_{-\infty}^{\infty} \hspace{-3mm}\rd u\, u  \hspace{-1mm} \int_{-\infty}^{\infty} \hspace{-3mm} \rd v\int_{-\pi}^{\pi} \hspace{-2mm} \rd \tau \frac{\p F_0}{\p v_R}(R,v_R',v_{\phi}') \hspace{-1.5mm}  \notag\\
&\times \, e^{-i s \tau + i \mu (u \sin \tau - v [\cos \tau + 1])}.
\end{align}
We can straightforwardly show that $\mathcal{F}(R,s,\mu)$ is real if the DF has the form ${F_0(R,v_R,v_{\phi})\!=\!g_R [u^2+v^2 ]}$, by 
changing variables $(v,\tau) \mapsto (-v,-\tau)$. In that case, $u^2+v^2$ is conserved along its trajectory by Jeans theorem. It follows that
\begin{align}
\mathcal{F}= \frac{\sigma_R^2 \kappa_{\star}}{2 \Omega_{\star} \Sigma_{\star}} \frac{s^2-1}{ s \sin(\pi s)} \hspace{-0mm}  &\int_{-\infty}^{\infty} \hspace{-3mm}\rd u\, u  \hspace{-1mm} \int_{-\infty}^{\infty} \hspace{-3mm} \rd v\, g_R'(u^2\!+\!v^2) \hspace{-1mm} \int_{-\pi}^{\pi} \hspace{-3mm} \rd \tau \, (u \cos \tau \!+\! v \sin \tau) \hspace{-1.5mm}  \notag\\
&\times \, e^{-i s \tau + i \mu (u \sin \tau - v [\cos \tau + 1])}. \label{eq:defF}
\end{align}
Expanding the last exponential in $\mu$, we obtain the leading order in $\mu$
\begin{align}
\mathcal{F}&= \frac{\sigma_R^2 \kappa_{\star}}{2 \Omega_{\star} \Sigma_{\star}} \frac{s^2-1}{ s \sin(\pi s)} \hspace{-1mm}  \int_{-\infty}^{\infty} \hspace{-3.5mm}\rd u\, u  \hspace{-1.5mm} \int_{-\infty}^{\infty} \hspace{-4mm} \rd v\, g_R'(u^2\!+\!v^2) \hspace{-1.5mm} \int_{-\pi}^{\pi} \hspace{-3mm} \rd \tau  (u \cos \tau \!+\! v \sin \tau)  e^{-i s \tau} \notag\\
&=  -\frac{\sigma_R^2 \kappa_{\star}}{2 s \Omega_{\star} \Sigma_{\star}}  \hspace{-0mm}  \int_{-\infty}^{\infty} \hspace{-3mm}\rd u\, 2u  \hspace{-1mm} \int_{-\infty}^{\infty} \hspace{-3mm} \rd v\, g_R'(u^2+v^2) (s u - i v)\notag\\
&=  -\frac{\sigma_R^2 \kappa_{\star}}{2 \Omega_{\star} \Sigma_{\star}}  \hspace{-0mm}  \int_{-\infty}^{\infty} \hspace{-3mm}\rd u\, u\,2u  \hspace{-1mm} \int_{-\infty}^{\infty} \hspace{-3mm} \rd v\, g_R'(u^2+v^2),
\end{align}
where the last equality comes from the reality of $\mathcal{F}$, and where the error is smaller than the leading order by a factor of $\mathcal{O}(\mu)$. Now, applying integration by parts yields
\begin{align}
 \int_{-\infty}^{\infty} \hspace{-3mm}\rd u\, u\,2u \, g_R'(u^2\!+\!v^2)
 \!=\! \underbrace{\big[u \,g_R(u^2\!+\!v^2)\big]_{-\infty}^{\infty}}_{=0} \!\!-\!\! \int_{-\infty}^{\infty} \hspace{-3mm}\rd u\,g_R(u^2\!+\!v^2).
\end{align}
It follows that, at leading order in $\mu$,
\begin{align}
\mathcal{F}(R,s,\mu)
&=  \frac{\sigma_R^2 \kappa_{\star}}{2 \Omega_{\star} \Sigma_{\star}}  \hspace{-0mm}  \int_{-\infty}^{\infty} \hspace{-3mm}\rd u\,  \hspace{-1mm} \int_{-\infty}^{\infty} \hspace{-3mm} \rd v\, g_R(u^2+v^2) \notag\\
&=  \frac{1}{\Sigma_{\star}}  \hspace{-0mm}  \int_{-\infty}^{\infty} \hspace{-3mm}\rd v_{R}\,  \hspace{-1mm} \int_{-\infty}^{\infty} \hspace{-3mm} \rd v_{\phi}\, F_0(R,v_R,v_{\phi}) 
= 1.
\end{align}
Therefore, taking the limit ${\mu \!\rightarrow\! 0}$ yields ${\mathcal{F}(R,s,\mu\!=\!0)\!=\!1}$\sugg{.}
This is consistent with a cold disc being dynamically equivalent to a gas disc without pressure.
We can also show that $\mathcal{F}$ has a local maximum at ${\mu\!=\!0}$, and that ${\mathcal{F}(R,s,\mu) \!\rightarrow \!0}$ as ${\mu\!\rightarrow\! \pm \infty}$.

\iffalse
Furthermore, we have
\begin{align}
\mathcal{F}(s,0) = \frac{\Delta}{\widetilde{\omega}^2} =\frac{\widetilde{\omega}^2-\kappa_0^2}{\widetilde{\omega}^2} = 1-s^2, \end{align}
whereas $\mathcal{F}(s,\mu) \rightarrow 0$ as $\mu \rightarrow \pm \infty$. 
\fi
Finally, we can now reproduce the derivation given in Appendix~\ref{app:wkb_gas}, which yields
\begin{subequations}
\begin{align}
\mathrm{M}^{\star}_{pp} &\simeq  - \frac{ 2\pi G |k_p| \Sigma_{\star} \mathcal{F}_p}{\Delta_{\star}},\\
1-\mathrm{M}^{\star}_{pp} &\simeq  1+ \frac{ 2\pi G |k_p| \Sigma_{\star} \mathcal{F}_p}{\Delta_{\star}},
\end{align}
\end{subequations}
where $\mathcal{F}_p=\mathcal{F}(R=R_0^p)$.

\subsection{The coupled gas-star matrix}
\label{app:wkb_stellar_gas}

Since $-\mathbf{M}_{\star}$ and $\mathbf{I}-\mathbf{M}_{\star}$ commute, the determinant given in equation~\eqref{eq:det_coupled} can be reduced to
\begin{align}
\det [\mathbf{I}-\mathbf{M}] &= \det \left[(\mathbf{I}-\mathbf{M}_{\rm g})(\mathbf{I}-\mathbf{M}_{\star}) - \mathbf{L}_{\rm g}\,\mathbf{M}_{\star}\right].\label{eq:det_reduced_exact}
\end{align}
The matrix on the right-hand side is diagonal as a product of diagonal matrices. It follows that 
\begin{align}
\label{eq:coupled_dispersion_wkb}
\det [\mathbf{I}-\mathbf{M}] &= 
 \prod_{p} \big[(1-\rM_{pp}^{\rm g})(1-\rM_{pp}^{\star}) - \mathrm{L}_{pp}^{\rm g} \rM_{pp}^{\star}\big].
\end{align}
\sugg{The coupled disc therefore supports a mode only if} at least one factor in equation~\eqref{eq:coupled_dispersion_wkb} vanishes, that is, if
\begin{align}
\label{eq:expand_coupled_dispersion_wkb}
&\bigg(1\!-\!\frac{k^2 c_{\rm g}^2}{\Delta_{\rm g}} \!+\! \frac{ 2\pi G |k| \Sigma_{\rm g}}{\Delta_{\rm g}}\bigg) \bigg(1\!+\! \frac{ 2\pi G |k| \Sigma_{\star} \mathcal{F}}{\Delta_{\star}} \bigg) 
\notag\\ 
&\qquad \qquad \qquad \qquad  \!-\! \bigg(\frac{ 2\pi G |k| \Sigma_{\rm g}}{\Delta_{\rm g}}\bigg) \bigg( \frac{ 2\pi G |k| \Sigma_{\star} \mathcal{F}}{\Delta_{\star}}\bigg)\!=\!0.
\end{align}
which, \sugg{after some algebra,} can be rearranged as
\begin{align}
\frac{2\pi G |k| \Sigma_g }{\kappa^2-{\widetilde {\omega}}^2+c^2 k^2}+\frac{2\pi G |k|\Sigma_{\star}  \mathcal{F}}{\kappa^2-{\widetilde {\omega}}^2} 
  =1,
\end{align}
where $\widetilde {\omega}_{\rg}=\widetilde {\omega}_{\star}=\widetilde {\omega}$ and $ {\kappa}_{\rg}=  {\kappa}_{\star}=  {\kappa}$ in the cold-disc limit.

\section{The stellar distribution function}
\label{app:star_df}

\subsection{The even component}
\label{app:star_df_even}

We consider a \sugg{Kuzmin--Toomre} disc with characteristic length $a$ and total mass $M$, whose potential $\psi$ self-consistently generates the surface density $\Sigma$. The even stellar distribution function $F_{\re}(E,\Lz)$ is related to the surface density by
\begin{align}
\Sigma(R) = \int \rd \bv \, F_{\re}\left(\psi(R)+\frac{v^2}{2}, R v_{\phi}\right).
\end{align}
\citet{Miyamoto1971} computed a family of two-integral even distribution functions of the form\footnote{The distribution function given in equation~(4.5) of \citet{Pichon1997} corresponds to the fully rotating system. Equivalently, it corresponds to the $\alpha=1$ Lynden-Bell daemon parameterisation \citep{LyndenBell1960,Rozier2019} applied to the Miyamoto DF.}
\begin{align}
F_{\re}(E,\Lz)\!=\! \frac{M}{G M a} \frac{2m_{\mathrm{M}}+3}{4\pi^2} \mathcal{E}^{2m_{\rM}+2} {}_2 F_1\!\left(-m_{\mathrm{M}},\!-2\!-\!2m_{\mathrm{M}},\frac{1}{2},\!\frac{\mathcal{L}_z^2}{2 \mathcal{E}}\right),\!\!
\end{align}
where ${}_2F_1$ is a terminating Gauss hypergeometric function, $m_{\mathrm{M}}$ is a non-negative integer, and the reduced energy and angular momentum are defined as $\mathcal{E}=-aE/(GM)$ and $\mathcal{L}_z=L_z/\sqrt{GM a}$, respectively.
The $m_{\mathrm{M}}=0$ case corresponds to the isotropic disc, whereas the $m_{\mathrm{M}}=\infty$ case corresponds to a disc composed solely of circular orbits.

The stellar-disc DF, $F_{m_{\rM}}$, in the total potential $\psi$ follows from $\Sigma_{\star}=f_{\star}\Sigma$, where $f_{\star}=f_{\star}^{\rd}f_{\rd}=M_{\star}/M$:
\begin{align}
\Sigma_{\star}(R) =f_{\star} \Sigma(R) = \int \rd \bv \, f_{\star} F_{\re},
\end{align}
therefore
\begin{align}
F_{m_{\rM}}(E,\Lz)\!=\! \frac{f_{\star} M }{G M  a } \frac{2m_{\mathrm{M}}+3}{4\pi^2} \mathcal{E}^{2m_{\rM}+2} {}_2 F_1\!\left(-m_{\mathrm{M}},\!-2\!-\!2m_{\mathrm{M}},\frac{1}{2},\!\frac{\mathcal{L}_z^2}{2 \mathcal{E}}\right).
\end{align}

\subsection{The odd component}
\label{app:star_df_odd}

\begin{figure}
\centering
\includegraphics[width=0.48 \textwidth]{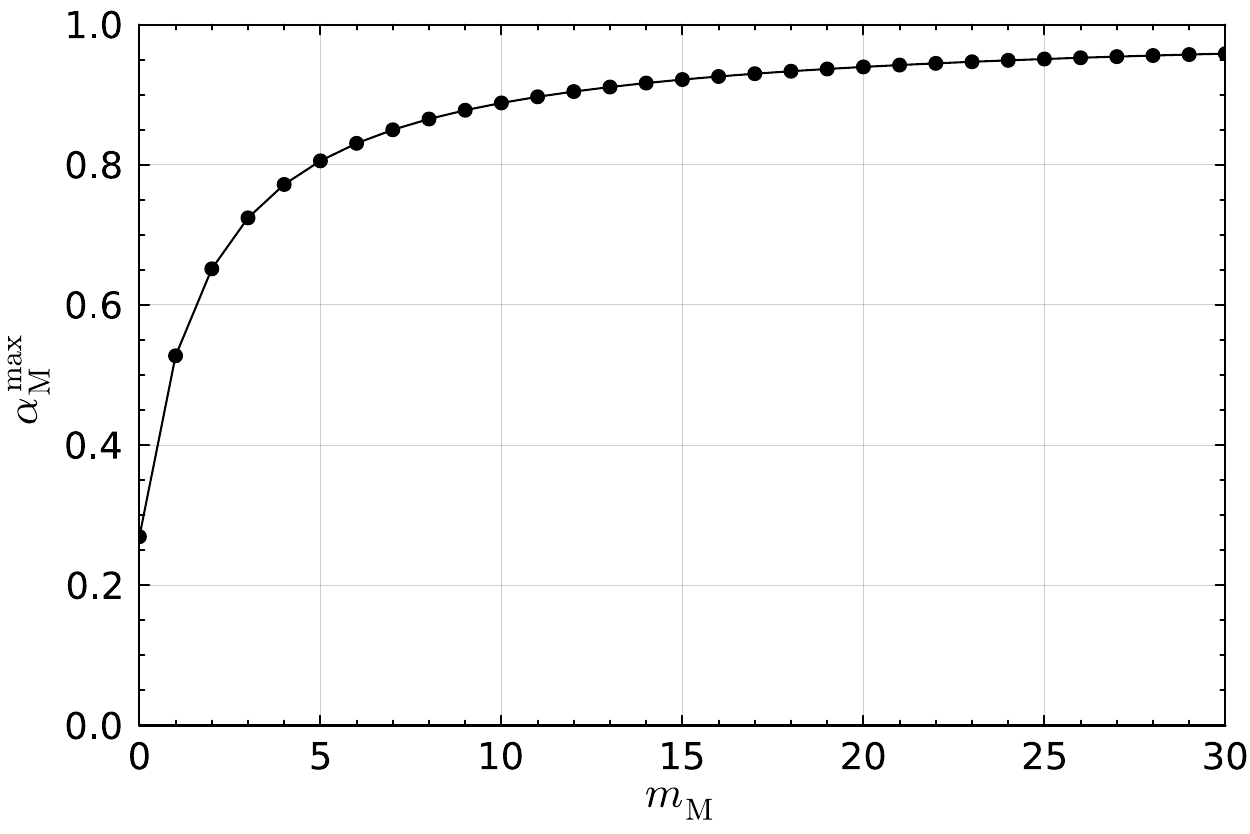}
\caption{Maximum value of the rotation parameter $\alpha_{\rM}$ as a function of $m_{\rM}$. }
\label{fig:alpha_max}
\end{figure}

We consider a rotation curve proportional to the circular velocity in the disc's centrifugal equilibrium:
\begin{align}
\langle v_{\phi} \rangle(R) = \alpha_{\rM} \sqrt{GM } \frac{R}{(R^2+a ^2)^{3/4}},
\end{align}
where $\alpha_{\rM} $ is a dimensionless parameter.  The odd component stellar distribution function $F_{\rm o}(E,\Lz)$ is related to the rotation curve by the relation
\begin{align}
\Sigma  \langle v_{\phi} \rangle = \int \rd \bv\,v_{\phi} \, F_{\rm o}\left(\psi(R)+\frac{v^2}{2}, R v_{\phi}\right).
\end{align}
\citet{Miyamoto1971} computed a family of odd DFs associated with that rotation curve and a given value of $m_{\rM}$. Their expressions read\footnote{This choice corresponds to the case $n=m_{\rM}$ described in \citet{Miyamoto1971}. In particular, it \sugg{maximises} the physical range in $\alpha_{\rM}$.}
\begin{align}
F_{\rm o}(E,\Lz)
&=
\frac{\alpha_{\rM} M }{ GM a }  \frac{ (4m_{\rM}+7)(4m_{\rM}+9)}{16\pi^2}\,\mathcal{E}^{2m_{\rM}+5/2} \mathcal{L}_z\notag\\
&\times{}_2 F_1\!\left(-m_{\rM},-\frac{5}{2}-2m_{\rM},\frac{3}{2},\frac{\mathcal{L}_z^2}{2 \mathcal{E}}\right).
\end{align}
As in the previous section, the odd component of the stellar-disc DF, $F_{\alpha_{\rM}}$, is
\begin{align}
F_{\alpha_{\rM}}(E,\Lz)
&=
\frac{f_{\star} \alpha_{\rM} M }{ GM a }  \frac{ (4m_{\rM}+7)(4m_{\rM}+9)}{16\pi^2}\,\mathcal{E}^{2m_{\rM}+5/2} \mathcal{L}_z\notag\\
&\times{}_2 F_1\!\left(-m_{\rM},-\frac{5}{2}-2m_{\rM},\frac{3}{2},\frac{\mathcal{L}_z^2}{2 \mathcal{E}}\right).
\end{align}
The average angular momentum of the stellar disc is then
\begin{align}
\langle L_z \rangle &=\frac{1}{M_{\star}} \int \rd \br\, R \,\Sigma_{\star}(R)\, \langle v_{\phi} \rangle(R) 
= \frac{8 \alpha_{\rM}}{5 } \sqrt{GM a }.
\end{align}
\iffalse
Furthermore, by including rotation, the anisotropy parameter becomes \kt{(check this + plot?)}
\begin{align}
\beta_{\phi}(R) &=
 \left[- 2m + 2(m+2)\,\alpha_{\rM}^2 \right]\,\frac{R^2}{R^2+a^2} .
\end{align}
Since $\beta_{\phi}\leq 1$  by construction, we must have that \begin{align}
 \alpha_{\rM}^2 \leq \frac{2m+1}{2m+4} \leq 1.
 \label{eq:alpha_sup}
  \end{align}

 \fi
We can also compute the maximum value of $\alpha_{\rM}$, which is given by
\begin{align}
\alpha_{\rM}^{\max} = \min_{(E,\Lz)} \frac{F_{\rm even}(E,\Lz)}{|F_{\rm odd}(E,\Lz)|},
\end{align}
where $F_{\rm even}=F_{m_{\rM}}$, $F_{\alpha_{\rM}}=\alpha_{\rM}F_{\rm odd}$, and $(E,\Lz)$ ranges over all physical values (see Appendix~\ref{app:circular_orbits}). Figure~\ref{fig:alpha_max} shows how $\alpha_{\rM}^{\max}$ depends on $m_{\rM}$.

\section{Circular orbits}
\label{app:circular_orbits}

Using conservation of energy, the orbit of a star with energy $E$ and angular momentum $\Lz$ is described by
\begin{align}
E = \psi(R) + \frac{v_R^2}{2} + \frac{L_z^2}{2 R^2},
\end{align}
where $L_z=R v_{\phi}$. Its boundaries of motion are given by the two solutions $R_{\rp}$ and $R_{\ra}$ when $v_R^2=0$. In the case of the total potential described in \sugg{Section}~\ref{sec:model}, we can rewrite this expression in the form
\begin{align}
E =-\frac{G M}{a s} + \frac{L_z^2}{2 a^2 (s^2-1)},
\end{align}
where we defined the radial variable $s\geq 1$ via the relation  $a^2 s^2 = R^2+a^2$. It follows that
\begin{align}
 \mathcal{E} s^3 -s^2+ \bigg( \frac{\mathcal{L}_z^2}{2}- \mathcal{E}\bigg)\,s + 1=0.
\end{align}
The circular orbit corresponds to the case for which the polynomial on the left-hand side has a solution with double multiplicity. This occurs when its discriminant vanishes, that is, 
\begin{align}
\label{eq:Lc_eq}
\frac{\mathcal{E}}{2} \mathcal{L}_z^6- \bigg(\frac{1}{4} + 3 \mathcal{E}^2\bigg) \mathcal{L}_z^4 +(10 \mathcal{E} + 6 \mathcal{E}^3)\mathcal{L}_z^2 -4\,\big(1- \mathcal{E}^2\big)^2=0.
\end{align}
This is a cubic equation in $\mathcal{L}_z^2$, which itself has the negative discriminant
$-\frac{1}{4} (1 + 27 \mathcal{E}^2)^3$. Therefore, equation~\eqref{eq:Lc_eq} has a single real \sugg{(non-negative, and zero only for $\mathcal{E}=1$)} root $\mathcal{L}_{\rc}^2$ for all ${0\! < \!\mathcal{E} \! \leq \! 1}$, that can be obtained using standard libraries for polynomial root finding. We can then recover the circular angular momentum via the relation $L_{\rc}^2 = \mathcal{L}_{\rc}^2 \,G M a$, and the physical orbits correspond to pairs $(E,\Lz)$ such that $|\Lz| \leq L_{\rc}(E)$.

\section{Implementation of the stellar matrix}
\label{app:matrix_stars_implementation}

\subsection{The even distribution function}
\label{app:matrix_stars_even}

Let us assume that the DF is even in $L_z$, that is, $F(E,-L_z)=F(E,L_z)$. 
It is straightforward to show that $\Omega_2$, $(\theta_2-\phi)$ and $\p F/\p L_z$ are odd in $L_z$, whereas all other quantities are even in $L_z$. It follows that $W_{q\ell}^{k_1k_2}(J,-L_z) =W_{q\ell}^{k_1,-k_2}(J,L_z) $, hence\footnote{In the case ${m\!=\!0}$, the summation on $k_1$  skips the term ${k_1\!=\!0}$ and the summation on ${k_2\!=\!\pm0\!=\!0}$ becomes a multiplication by $2 \delta_{k_2}^0$. \label{fn:sum_m_0}}
\begin{align}
\mathrm{M}^{\star}_{pq}&=(2\pi)^2  \hspace{-1mm}\sum_{k_1k_2} \delta_{m}^{k_2} \hspace{-1mm}\int_0^{\infty} \hspace{-3.5mm} \rd \suggm{J_R} \hspace{-1mm}\int_{0}^{\infty} \hspace{-3.5mm}\rd L_z \, \frac{\mathbf{k} \cdot \p F/\p \mathbf{J}}{\omega-\mathbf{k}\cdot \boldsymbol{\Omega}} \,W_{pm}^{k_1k_2}(\mathbf{J})\, W_{qm}^{k_1k_2}(\mathbf{J})\\
&+(2\pi)^2  \hspace{-1mm}\sum_{k_1k_2} \delta_{k_2}^{-m} \hspace{-1mm}\int_0^{\infty} \hspace{-3.5mm} \rd \suggm{J_R} \hspace{-1mm}\int_{0}^{\infty} \hspace{-3.5mm}\rd L_z \, \frac{\mathbf{k} \cdot \p F/\p \mathbf{J}}{\omega-\mathbf{k}\cdot \boldsymbol{\Omega}} \,W_{pm}^{k_1k_2}(\mathbf{J})\, W_{qm}^{k_1k_2}(\mathbf{J}) \notag \\
&=(2\pi)^2  \hspace{-1mm}\sum_{k_1}\sum_{k_2 = \pm m}\hspace{-0.5mm}\int_0^{\infty} \hspace{-3.5mm} \rd \suggm{J_R} \hspace{-1mm}\int_{0}^{\infty} \hspace{-3.5mm}\rd L_z \, \frac{\mathbf{k} \cdot \p F/\p \mathbf{J}}{\omega-\mathbf{k}\cdot \boldsymbol{\Omega}} \,W_{pm}^{k_1k_2}(\mathbf{J})\, W_{qm}^{k_1k_2}(\mathbf{J}), \notag
\end{align}
This expression slightly differs from that of \citet{Petersen2024}, which had the condition $k_2=m$. This is because they considered DFs that continuously vanished for $L_z \leq 0$ \citep[e.g., the Zang DF, see][]{Zang1976}, and as such, were neither even in $L_z$ nor had any contribution to the $L_z$-integral over $(-\infty,0)$. In practice, we updated the \texttt{LinearResponse.jl}\footnote{\href{https://github.com/JuliaStellarDynamics/LinearResponse.jl/tree/v0.11.0}{https://github.com/JuliaStellarDynamics/LinearResponse.jl}} package in order to use it for the calculation of the response matrix of a DF that is even in $L_z$.

\subsection{The odd distribution function}
\label{app:matrix_stars_odd}

We now consider a DF that is odd in $L_z$, that is, $F(E,-L_z)=-F(E,L_z)$. We obtain the same relations as in the previous section, apart from the fact that $\p F/\p L_z$ is now even in $L_z$ and $\p F/\p E$ is now odd in $L_z$. It follows that\footnote{In the case ${m\!=\!0}$, we have $k_2=0$ and we can show that $\mathrm{M}^{\star}_{pq}=0$ by considering the change of variable $L_z \mapsto -L_z$.}
\begin{align}
\mathrm{M}^{\star}_{pq}&=(2\pi)^2  \hspace{-1mm}\sum_{k_1k_2} \delta_{m}^{k_2} \hspace{-1mm}\int_0^{\infty} \hspace{-3.5mm} \rd \suggm{J_R} \hspace{-1mm}\int_{0}^{\infty} \hspace{-3.5mm}\rd L_z \, \frac{\mathbf{k} \cdot \p F/\p \mathbf{J}}{\omega-\mathbf{k}\cdot \boldsymbol{\Omega}} \,W_{pm}^{k_1k_2}(\mathbf{J}) \, W_{qm}^{k_1k_2}(\mathbf{J}) \\ &-(2\pi)^2  \hspace{-1mm}\sum_{k_1k_2} \delta_{k_2}^{-m} \hspace{-1mm}\int_0^{\infty} \hspace{-3.5mm} \rd \suggm{J_R} \hspace{-1mm}\int_{0}^{\infty} \hspace{-3.5mm}\rd L_z \, \frac{\mathbf{k} \cdot \p F/\p \mathbf{J}}{\omega-\mathbf{k}\cdot \boldsymbol{\Omega}} \,W_{pm}^{k_1k_2}(\mathbf{J}) \, W_{qm}^{k_1k_2}(\mathbf{J}) \notag\\
&=(2\pi)^2  \hspace{-1mm}\sum_{k_1}\hspace{-1mm} \sum_{k_2 = \pm m} \hspace{-1.5mm}\sgn(k_2 m)\hspace{-1mm}\int_0^{\infty} \hspace{-3.5mm} \rd \suggm{J_R} \hspace{-1mm}\int_{0}^{\infty} \hspace{-3.5mm}\rd L_z \, \frac{\mathbf{k} \cdot \p F/\p \mathbf{J}}{\omega-\mathbf{k}\cdot \boldsymbol{\Omega}}W_{pm}^{k_1k_2}(\mathbf{J})\, W_{qm}^{k_1k_2}(\mathbf{J}) .\notag
\end{align}
To compute this matrix using \texttt{LinearResponse.jl}, we added an option to switch the sign for the $(k_2,-m)$ contribution.

\section{Pressure strength}
\label{app:def_epsilon}

Let us consider the parameter $\varepsilon_0$ defined by equation~\eqref{eq:def_eps0}, 
where we set the polytropic exponent to $\Gamma=4/3$ and define the total gas mass fraction as $f_{\rm g}=(1-f_{\star}^{\rd})f_{\rd}$. Following \citet{Aoki1979}, the rotational kinetic energy $T_0$ and the two-dimensional virial pressure term $U_0$ of the gas disc, subject to the total potential $\psi$, are
\begin{align}
T_0 =  \frac{ f_{\rm g}\left(1- f_{\rm g}^{1/3}\,\varepsilon_0\right)G M^2}{8 a}
\hspace{1.2mm};\hspace{1.2mm}
U_0 = \frac{f_{\rm g}^{4/3} \,\varepsilon_0 \,G M^2}{8 a}.\!\!
\end{align}
The potential energy $W_0$ includes the gas disc's self-gravity and its interaction with the stellar disc and dark matter halo. It is therefore
\begin{align}
W_0 &= \frac{1}{2} \int \rd \br \,\Sigma_{\rm g} \,\psi_{\rm g} +\int \rd \br \,\Sigma_{\rm g} \left(\psi_{\star} + \psi_{\rm h} \right)\\
&= -\frac{f_{\rm g}^2 G M^2}{4 a} - \frac{f_{\rm g}\,(1-f_{\rm g})\, G M^2}{2 a}
= -\frac{f_{\rm g}\,(2-f_{\rm g})\, G M^2}{4 a}. \notag
\end{align}
The total energy $E_0$ is therefore given by
\begin{align}
E_0=T_0+W_0+U_0=-\frac{f_{\rm g}\,(3-2f_{\rm g})\,GM^2}{8a}.
\end{align}
It follows that
\begin{align}
\label{eq:pressure_strength_fg}
\frac{U_0}{|E_0|}
= \frac{f_{\rm g}^{4/3}\,\varepsilon_0 \,G M^2}{8 a} \frac{8a} {f_{\rm g}\,(3-2f_{\rm g})\,GM^2} =\frac{f_{\rm g}^{1/3} \varepsilon_0}{3-2f_{\rm g}} .
\end{align}
As $f_{\rm g}\rightarrow 0$, the gas disc becomes dominated by the external gravitational potential, so the relative pressure contribution becomes negligible. The limit $f_{\rm g}\rightarrow 1$ corresponds to an isolated gas disc, and we recover the relation obtained by \citet{Aoki1979}.

\section{Beyond the \texorpdfstring{$m=2$}{m=2} response}
\label{app:figures}

\begin{figure}
\centering
\includegraphics[width=0.45 \textwidth]{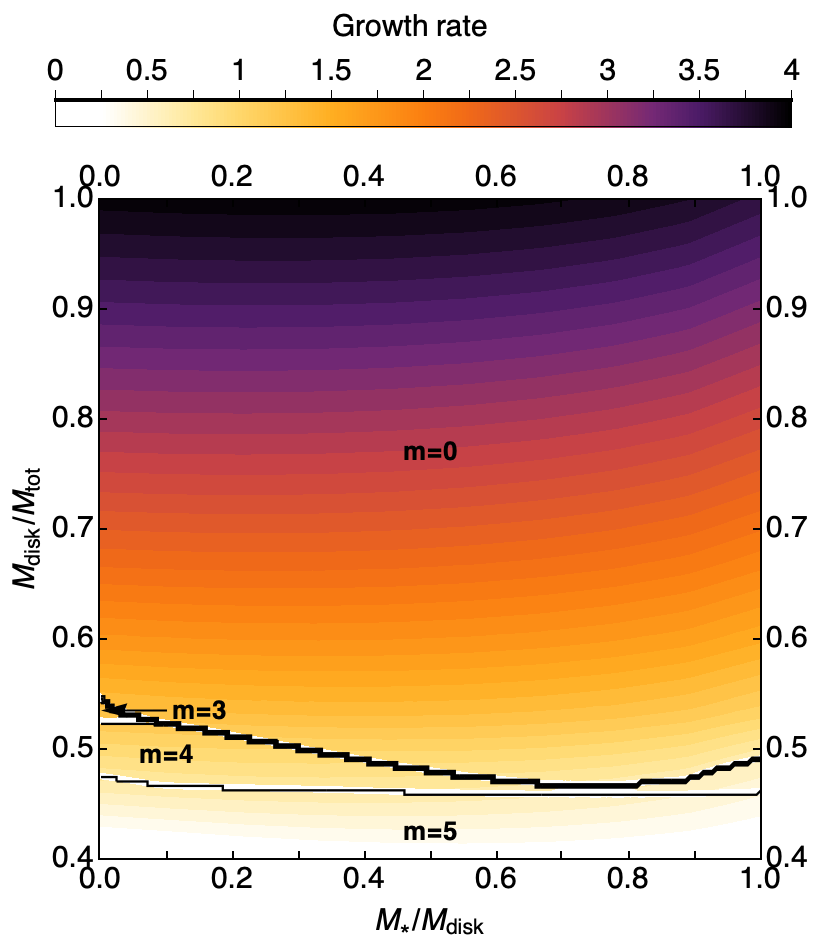}
\caption{Maximum growth rates for the first six azimuthal modes, $m=0,\ldots,5$, in the rotating case. Labels identify the mode with the largest growth rate.
}
\label{fig:max_GR_m}
\end{figure}

This paper focuses on analysing disc stability for the $m=2$ mode. The theory can, however, be applied to any azimuthal number $m$. Figure~\ref{fig:max_GR_m} shows the growth rate of the dominant mode across the same parameter space as Figure~\ref{fig:GR_ang_m_2_rot}, and identifies the regions in which each type of instability dominates.
As the dark component becomes more massive, the dominant mode has a larger value of $m$. This is consistent with the finding of \citet{Toomre1981}, who reported the relation $1/m \propto M_{\rm disk}/M_{\rm tot}$ for a qualitatively similar system. Although the regions dominated by each $m$ depend on the dynamical temperatures of both the gas and stellar discs, the qualitative top-to-bottom ordering of the $m$ regions appears unchanged.

\end{appendix}
\end{document}